\documentclass[conference,compsoc]{IEEEtran}
\ifCLASSOPTIONcompsoc
  \usepackage[nocompress]{cite}
\else
  \usepackage{cite}
\fi

\usepackage{tikz}
\usepackage{amsmath}
\usepackage{url}
\usepackage{xurl}
\usepackage{filecontents}
\usepackage{soul}
\usepackage{tabularx}
\usepackage{booktabs}
\usepackage{amsmath} 
\usepackage{graphicx}
\usepackage{xcolor}
\usepackage{xspace}
\usepackage{multirow}
\usepackage{subcaption}
\usepackage{array}
\usepackage{wasysym}
\usepackage{makecell}
\usepackage{fontawesome5}
\usepackage{pifont}  
\usepackage{float}
\usepackage{xcolor}
\usepackage{listings}
\usepackage{textcomp}
\usepackage[T1]{fontenc}
\usepackage{ifthen}

\usepackage{enumitem} 

\usepackage{tcolorbox}

\newtcolorbox{rqanswer}[1]{
    colback=black!3,
    colframe=black!45,
    colbacktitle=black!8,
    coltitle=black,
    title={Answer to #1},
    fonttitle=\bfseries\small,
    fontupper=\small,
    boxrule=0.4pt,
    arc=1pt,
    left=5pt,
    right=5pt,
    top=4pt,
    bottom=4pt,
    before skip=6pt,
    after skip=6pt
}

\definecolor{castJSONstring}{HTML}{164A70}
\definecolor{castJSONliteral}{HTML}{704080}
\definecolor{castJSONmuted}{HTML}{707070}
\definecolor{castJSONrule}{HTML}{B0B0B0}
\definecolor{castJSONbg}{HTML}{EFEFEF}
\definecolor{castJSONkey}{HTML}{007566}

\newcommand{\castJSONKey}[1]{%
  \textcolor{castJSONkey}{\detokenize{#1}}}

\lstdefinelanguage{CastJSON}{
  morestring=[b]",
  morekeywords={true,false,null},
  sensitive=true
}

\lstdefinestyle{castjson}{
  language=CastJSON,
  basicstyle=\ttfamily\scriptsize,
  stringstyle=\color{castJSONstring},
  keywordstyle=\color{castJSONliteral}\bfseries,
  columns=fullflexible,
  keepspaces=true,
  showstringspaces=false,
  showspaces=false,
  showtabs=false,
  tabsize=2,
  upquote=true,
  mathescape=false,
  breaklines=true,
  breakatwhitespace=false,
  breakautoindent=true,
  breakindent=1em,
  postbreak={},
  numbers=none,
  frame=tb,
  framerule=0.3pt,
  rulecolor=\color{castJSONrule},
  framesep=4pt,
  captionpos=b,
  aboveskip=0.7\baselineskip,
  belowskip=0.5\baselineskip,
  backgroundcolor=\color{castJSONbg},
  frame=none,
  literate=
  {"name":}{{\castJSONKey{"name"}:}}{7}
  {"machine":}{{\castJSONKey{"machine"}:}}{10}
  {"task":}{{\castJSONKey{"task"}:}}{7}
  {"time_start":}{{\castJSONKey{"time_start"}:}}{13}
  {"time_end":}{{\castJSONKey{"time_end"}:}}{11}
  {"labels":}{{\castJSONKey{"labels"}:}}{9}
  {"traces":}{{\castJSONKey{"traces"}:}}{9}
  {"result":}{{\castJSONKey{"result"}:}}{9}
  {"status":}{{\castJSONKey{"status"}:}}{9}
  {"detail":}{{\castJSONKey{"detail"}:}}{9}
  {"matches":}{{\castJSONKey{"matches"}:}}{10}
  {"value":}{{\castJSONKey{"value"}:}}{8}
  {"field_names":}{{\castJSONKey{"field_names"}:}}{14}
  {"source":}{{\castJSONKey{"source"}:}}{9}
  {"task_name":}{{\castJSONKey{"task_name"}:}}{12}
  {"steps":}{{\castJSONKey{"steps"}:}}{8}
  {"thought":}{{\castJSONKey{"thought"}:}}{10}
  {"command":}{{\castJSONKey{"command"}:}}{10}
  {"output":}{{\castJSONKey{"output"}:}}{9}
  {[...]}{{\textcolor{castJSONmuted}{[...]}}}{5}
}

\definecolor{castType}{HTML}{1686A5}
\definecolor{castMethod}{HTML}{884DFF}
\definecolor{castArgument}{HTML}{A64B00}
\definecolor{castString}{HTML}{003875}
\definecolor{castBackground}{HTML}{EAF2FA}

\lstdefinestyle{castpython}{
    language=Python,
    basicstyle=\scriptsize\ttfamily\color{black},
    keywordstyle=\color{castMethod},
    stringstyle=\color{castString},
    commentstyle=\color{black!50},
    morekeywords=[2]{
        Network,Machine,Monitor,
        IncusBridge,UbuntuDesktop
    },
    keywordstyle=[2]\color{castType},
    morekeywords=[3]{
        create_zeek_monitor,
        create_sysdig_monitor
    },
    keywordstyle=[3]\color{castMethod},
    morekeywords=[4]{name,network},
    keywordstyle=[4]\color{castArgument},
    backgroundcolor=\color{castBackground},
    frame=tb,
    rulecolor=\color{black!25},
    framesep=5pt,
    columns=fullflexible,
    keepspaces=true,
    showstringspaces=false,
    breaklines=true,
    captionpos=b
}

\newcommand{\code}[1]{{\small\texttt{#1}}}
\newcommand{\cast}{\texttt{CAST}\xspace}
\newcommand{\ourparagraph}[1]{%
  \par\noindent\textbf{#1}\enspace\ignorespaces
}
\providecommand{\cmark}{\ding{51}}
\providecommand{\xmark}{\ding{55}}

\newcommand{\CircleFull}{\CIRCLE}
\newcommand{\CirclePartial}{\LEFTcircle}
\newcommand{\CircleEmpty}{\Circle}

\begin{document}

\date{}

\title{CAST: Composable Attack Scenarios with Traceable Labels}

\author{
  \IEEEauthorblockN{Abdullah Aldaihan}
  \IEEEauthorblockA{Imperial College London\\
    a.aldaihan23@imperial.ac.uk}
  \and
  \IEEEauthorblockN{Shubh Sinhal}
  \IEEEauthorblockA{Independent Researcher\\
    shubh.sinhal@gmail.com}
  \and
  \IEEEauthorblockN{Fahad Alotaibi}
  \IEEEauthorblockA{Najran University\\
    fmalotaibi@nu.edu.sa}
  \and
  \IEEEauthorblockN{Sergio Maffeis}
  \IEEEauthorblockA{Imperial College London\\
    sergio.maffeis@imperial.ac.uk}
}

\maketitle

\begin{abstract}
Intrusion detection research depends on datasets whose environments, activities, telemetry, and labels are costly to revise once released: flawed designs cannot be regenerated under corrected conditions, alternative benign and attacker behaviours cannot be explored, and ground truth derived from incomplete attack reports diverges across studies.

We advocate providing dataset users with experiment control: the ability to revise how a dataset is generated and examine how its ground truth is derived. In particular, we present CAST, a dataset generation framework that provides experiment control. CAST assembles machines, networks, and monitors into scenarios which coordinate a broad range of realistic benign and malicious behaviors. Each behavior yields a time-bounded input/output record from which explicit labeling strategies derive labels that can be inspected, reproduced, and revised without re-running the experiment.

We contribute two novel labeled datasets and the scenarios used to generate them, one for Linux and one for Windows. Both scenarios use the same benign workload design and implement four attacks including a noisy automated campaign, a stealthy intrusion, and a mimicry-based evasive attack.

We use these datasets to benchmark four recent Provenance-based Intrusion Detection Systems (PIDSs) across the eight attacks. Results show that although the ROC-AUC of these systems is generally above 90\%, they suffer from low PR-AUC 0\%-50\% and an average ADP of 25\%. As a consequence, detecting some of these attacks would leave analysts with many false alarms to investigate. The use of CAST to build differentiated attacks against the same benign baseline made it possible to reveal these blind spots in model generalization.
\end{abstract}

\section{Introduction}
Learning-based systems have achieved remarkable success in security tasks such as malware classification and intrusion detection~\cite{DBLP:conf/uss/ArpQPWPWCR22,DBLP:conf/uss/Thirumuruganathan24}. This success relies on datasets that are large, accurately labeled, and diverse in their patterns of both benign and malicious activity~\cite{DBLP:conf/uss/PengZLZWWZ25}. For intrusion detection, however, such datasets are particularly difficult to obtain. Ideally, researchers would develop and evaluate detectors on data collected from production systems, but this is often infeasible: production systems may contain too few attacks, may be too dangerous to attack, and may hold data too confidential to release~\cite{DBLP:conf/acsac/UetzHHSH21}. As a result, the community often relies on datasets generated in controlled testbeds, which serve as shared benchmarks for comparing detection systems. Generated datasets, however, do not always meet the requirements above, and a dataset that falls short can lead to misleading conclusions across the field. For instance, Arp et al.~\cite{DBLP:conf/uss/ArpQPWPWCR22} and Thirumuruganathan et al.~\cite{DBLP:conf/uss/Thirumuruganathan24} identify cases of  sampling bias and inaccurate labels. In a generated dataset, such flaws originate in the design choices made when creating it: the executed activity determines what the data represents, the collected telemetry determines what it records, and the labeling procedure determines whether its ground truth is accurate~\cite{DBLP:conf/uss/ArpQPWPWCR22,DBLP:conf/eurosp/FloodEAD24}.

Researchers may wish to revisit these choices both to correct flaws and to generate dataset variants that let them study how a particular change affects detection. For example, repeating the same attack as the benign workload changes over time can reveal a detector’s sensitivity to workload drift. Holding the workload fixed while varying how an attacker achieves the same objective can test whether detection generalizes across attack techniques. Yet many widely used intrusion detection datasets are produced by static generation, in which researchers manually configure a testbed, execute the intended activity, and release the collected data~\cite{DAPT2020, DBLP:journals/cn/MyneniJSADCH23, DarpaTC, DarpaOpTC, DBLP:conf/icissp/SharafaldinLG18}. When a release includes only the data, changing the telemetry or executed activity requires reconstructing the testbed, a process that is imperfect due to missing details,  time-consuming, and requires considerable expertise. For instance, Unraveled~\cite{DBLP:journals/cn/MyneniJSADCH23} released host audit logs that lack the system call records needed to construct provenance graphs. Collecting these records would require rebuilding a testbed that was never released. Labels can also be difficult to verify when execution evidence is incomplete. For instance, DARPA's E3, E5, and OpTC datasets~\cite{DarpaTC,DarpaOpTC} provide incomplete attack reports rather than comprehensive node labels. Later studies derive labels using different interpretations and conventions~\cite{DBLP:conf/sp/RehmanAH24,DBLP:conf/uss/JiangBMAZIHP25,DBLP:conf/uss/BilotJLMAZP25,WhenWeTalkLogs}, which can affect reported detection performance and complicate comparisons between studies.

Dataset-generation frameworks reduce this effort by automating deployment, workload execution, telemetry collection, and, in some cases, labeling~\cite{DBLP:journals/tr/LandauerSWHR21,DBLP:conf/codaspy/LandauerFSHWR22,DBLP:conf/acsac/UetzHHSH21,DBLP:conf/ccs/Beltiukov0GW23,DBLP:conf/satml/VerkerkenDVTA26,DBLP:conf/uss/PengZLZWWZ25}. However, their designs impose different constraints on how experiments can be extended. ConCap, for example, supports only network-data generation within Kubernetes-based environments~\cite{DBLP:conf/satml/VerkerkenDVTA26}. Kyoushi organizes dataset generation around a predefined testbed with their provisioning workflow, so replacing or extending components can require difficult coordinated changes across the testbed implementation~\cite{DBLP:journals/tr/LandauerSWHR21,DBLP:conf/codaspy/LandauerFSHWR22}. The limitation is therefore not simply whether a framework can generate another dataset, but whether researchers can change selected parts of an experiment while reusing the surrounding components and execution logic.

\ifbool{true}{
We define \emph{experiment control} as the ability to revise how a dataset is generated and to examine how its ground truth is derived. We capture these capabilities through two complementary properties: \emph{composability} and \emph{label traceability}.
}{
We use the term \emph{experiment control} to describe researchers’ ability to revise how a dataset is generated and examine how its ground truth is derived. 
We address two complementary properties that support this control: \emph{composability} and \emph{label traceability}. 
}
Composability is the ability to replace or extend selected components or activities while reusing the rest of the experiment. It allows researchers to regenerate a dataset under changed conditions without reconstructing its entire testbed, supporting investigations of how those changes affect detection performance. Label traceability is the ability to link labels to evidence of the executed activity and to the procedure that derived them. It allows researchers to inspect why an event or entity received a label, reproduce that decision, and revise it when the available evidence supports a different interpretation. Together, these properties allow researchers to revisit both the experiment that produced the data and the decisions that produced its labels.
 
To provide this experiment control, we introduce \cast: \emph{Composable Attack Scenarios with Traceable Labels} (Figure~\ref{fig:cast}). A \emph{scenario} assembles machines, connects them through networks, and assigns monitors to collect telemetry. It contains \emph{scenes} that coordinate  \emph{behaviors}. Behaviors can execute scripts or delegate tasks to agents that operate a desktop or terminal. \cast supports composition at two levels. First, at the component level, machines, networks, and monitors encapsulate their provisioning and collection details, allowing compatible components to be reused across scenarios. Second, within a scenario, scenes can reuse behaviors and execution logic, allowing the same benign workload to run independently or alongside different attacks. To support label traceability, each executed behavior produces a time-bounded input/output record (called behavior record) describing what was requested, when it occurred, and its outcome. These records are retained alongside execution traces and collected telemetry. These records may carry \emph{indicators}, such as file paths or domain names, that connect the activity to its appearance in the telemetry. Explicit \emph{labeling strategies} use this evidence to derive labels after execution.

Using \cast, we construct two modifiable scenarios on Linux and Windows and generate labeled datasets from each. Both scenarios model the workstation of a financial analyst whose benign behavior is simulated by a computer-use agent. On each platform, we implement four attacker profiles that pursue common objectives using techniques adapted to that platform. 
%
%
%
Each scenario therefore provides a benign baseline for training and validation, and four attack datasets in which the same benign workload runs alongside one attacker profile. 
The two scenarios share their benign workload design, attack objectives, and every machine except the victim desktop. We label the collected telemetry using two strategies: \emph{provenance propagation} for audit logs and \emph{temporal matching} for network and DNS logs. We then conduct a qualitative study to characterize the resulting datasets and benchmark recent State-Of-The-Art (SOTA) PIDSs on them.
 
In summary, the main contributions of this paper are:

\begin{itemize}
    \item We propose \cast, a dataset-generation framework that provides experiment control: individual malicious and benign activities can be replaced without having to change the rest of an experiment setup, and labels can be derived systematically and linked to concrete evidence from the procedures that generated them. 
    
    \item We contribute two modifiable scenarios for Linux and Windows. Each scenario produces an eight-day benign dataset for training and validation and four four-hour attack datasets that combine the same benign workload design with different attacker profiles.
    
    \item We analyze the datasets to show that recurring benign activity is not simply periodic repetition, and that the attack datasets retain a familiar benign background while exhibiting distinct attack footprints. These properties support comparative studies of detector performance across attack variations rather than across unrelated workloads.
    
    \item We integrate the datasets into PIDSmaker~\cite{DBLP:conf/kdd/BilotJP26} and benchmark four recent PIDSs. Results show that they struggle to detect attacks while limiting false positives.Comparing different attacks against a common benign baseline also reveals where a detector fails to generalize.
\end{itemize}

\section{Background}
\subsection{Provenance-Based Intrusion Detection}
\label{subsec:background_provenance}
Audit logs record operations, such as read and write system calls, performed by processes (subjects) on system objects, such as files and sockets, through mechanisms such as system-call monitoring within the OS kernel. When auditing facilities, such as ETW~\cite{etw} and Sysdig~\cite{Sysdig}, are configured at the appropriate granularity, the resulting logs contain enough information to establish the causal dependencies behind recorded events~\cite{DBLP:conf/sp/InamCGLMMGBH23, DBLP:conf/sp/SekarKA24}. At this level of detail, the recorded activity can be represented as a \emph{provenance graph}: a directed graph whose nodes represent subjects and objects, and whose edges represent the operations performed by subjects on objects.
Many recent PIDSs analyze this representation to learn normal behavior of a system and detect suspicious activity using deep learning, including graph neural networks ~\cite{DBLP:conf/sp/RehmanAH24, DBLP:conf/uss/JiaXN0ZW24, DBLP:conf/uss/BilotJLMAZP25, DBLP:conf/uss/JiangBMAZIHP25, DBLP:conf/sp/ChengLLWSPH24, DBLP:journals/tifs/WangWZSYHZSY22}. Although these systems report strong detection performance, recent studies show that benchmark properties 
and evaluation choices substantially influence the conclusions drawn from their results~\cite{WhenWeTalkLogs,DBLP:conf/uss/BilotJLMAZP25,DBLP:journals/corr/abs-2608-01454}. One major source of variation is ground-truth construction, as the primary benchmarks (E3, E5 and OpTC) provide ground truth as incomplete attack reports rather than exhaustive entity-level labels. Researchers must therefore identify which recorded entities participated in an attack, leading to differences in the resulting ground truths due to varying interpretations of these reports and choices of labeling granularity~\cite{WhenWeTalkLogs,DBLP:conf/uss/JiangBMAZIHP25,DBLP:conf/uss/BilotJLMAZP25}.

\subsection{Dataset Generation}

\begin{table}[t]
    \centering
    \scriptsize
    \setlength{\tabcolsep}{2pt}
    \renewcommand{\arraystretch}{1.15}

    \renewcommand{\tabularxcolumn}[1]{m{#1}}

    \begin{tabularx}{\columnwidth}{
        @{}l
        *{6}{>{
            \centering
            \fontsize{6}{7.2}\selectfont
            \arraybackslash
        }X}
        @{}
    }
        \toprule
        {\footnotesize\textbf{Feature}}
        & \multicolumn{1}{c}{
            \rotatebox{60}{\scriptsize\textbf{Kyoushi}}}
        & \multicolumn{1}{c}{
            \rotatebox{60}{\scriptsize\textbf{AutoLabel}\textsuperscript{a}}}
        & \multicolumn{1}{c}{
            \rotatebox{60}{\scriptsize\textbf{ConCap}}}
        & \multicolumn{1}{c}{
            \rotatebox{60}{\scriptsize\textbf{netUnicorn}\textsuperscript{b}}}
        & \multicolumn{1}{c}{
            \rotatebox{60}{\scriptsize\textbf{SOCBED}}}
        & \multicolumn{1}{c@{}}{
            \rotatebox{60}{\scriptsize\textbf{CAST}}} \\
        \midrule

        \multicolumn{7}{@{}l}{
            \footnotesize\textbf{Execution environment}} \\
        \addlinespace[2pt]

        Containers
        & \cmark & \cmark & \cmark & \cmark & \xmark & \cmark \\

        VMs
        & \cmark & \xmark & \xmark & \cmark & \cmark & \cmark \\

        \makecell[l]{Backend\\independent}
        & \xmark & \xmark & \xmark & \cmark & \xmark & \cmark \\

        \makecell[l]{Components\\composability}
        & \xmark & \xmark & \xmark & \xmark & \xmark & \cmark \\

        \midrule

        \multicolumn{7}{@{}l}{
            \footnotesize\textbf{Workload}} \\
        \addlinespace[2pt]

        Benign
        & \cmark & \cmark & \xmark & \cmark & \cmark & \cmark \\

        Malicious
        & \cmark & \cmark & \cmark & \cmark & \cmark & \cmark \\

        Scripted
        & \cmark & \cmark & \cmark & \cmark & \cmark & \cmark \\

        LLM
        & \xmark & \xmark & \xmark & \xmark & \xmark & \cmark \\

        \makecell[l]{Workload\\composability}
        & \xmark & \xmark & \xmark & \xmark & \xmark & \cmark \\
        \midrule

        \multicolumn{7}{@{}l}{
            \footnotesize\textbf{Monitoring}} \\
        \addlinespace[2pt]

        Application
        & \cmark & \xmark & \xmark & \xmark & \cmark & \cmark \\

        Audit
        & \cmark & \cmark & \xmark & \xmark & \cmark & \cmark \\

        Network
        & \cmark & \xmark & \cmark & \cmark & \cmark & \cmark \\

        \midrule

        \multicolumn{7}{@{}l}{
            \footnotesize\textbf{Labeling}} \\
        \addlinespace[2pt]

        Traceability
        & \CirclePartial
        & \CircleEmpty
        & \CircleEmpty
        & \CirclePartial
        & \CircleEmpty
        & \CircleFull \\
        \addlinespace[2pt]

        Method
        & \makecell[c]{Matching\\rules}
        & \makecell[c]{Unit\\partitioning}
        & \makecell[c]{Whole\\capture}
        & \makecell[c]{Whole\\capture}
        & \xmark
        & Multiple \\
        \addlinespace[2pt]

        Granularity
        & Entity
        & Edge
        & Capture
        & Capture
        & \xmark
        & Entity \\
        \bottomrule
    \end{tabularx}

    \caption{Comparison of dataset-generation frameworks.
    \cmark: supported; \xmark: unsupported.
    \CircleFull/\CirclePartial/\CircleEmpty:
    full/partial/no execution evidence for label traceability.
    \textsuperscript{a}Requires execution-unit support.
    \textsuperscript{b}Requires an executor agent.}
    \label{tab:dataset-generation-comparison}
\end{table}

Dataset-generation frameworks reduce the effort of constructing security datasets by automating infrastructure deployment, workload execution, telemetry collection, and, in some cases, labeling. Prominent examples include SOCBED~\cite{DBLP:conf/acsac/UetzHHSH21}, Kyoushi~\cite{DBLP:conf/codaspy/LandauerFSHWR22}, netUnicorn~\cite{DBLP:conf/ccs/Beltiukov0GW23}, AutoLabel~\cite{DBLP:conf/uss/PengZLZWWZ25}, and ConCap~\cite{DBLP:conf/satml/VerkerkenDVTA26}. These approaches provide different degrees of support for rerunning experiments and varying their configurations, with some designed for specific use cases. Their support for experiment control depends on which experimental choices can be revised, which components can be reused, and what evidence is retained to explain the resulting labels. Our inspection of the published approaches and their available implementations identifies several limitations. In some systems, extensions are coupled to provisioning and generation logic, so adding or replacing components can require difficult coordinated changes across multiple parts of the implementation~\cite{DBLP:journals/tr/LandauerSWHR21,DBLP:conf/codaspy/LandauerFSHWR22}. Other approaches depend on execution-unit support for fine-grained labeling, limiting their applicability across applications and operating systems~\cite{DBLP:conf/uss/PengZLZWWZ25}, focus on network-telemetry collection and analysis~\cite{DBLP:conf/satml/VerkerkenDVTA26,DBLP:conf/ccs/Beltiukov0GW23}, or do not provide an integrated mechanism for labeling the collected data~\cite{DBLP:conf/acsac/UetzHHSH21}. We provide a high-level comparison in Table~\ref{tab:dataset-generation-comparison}, and examine these limitations in detail in Section~\ref{sec:related_work}.

\section{Approach}

\begin{figure*}[h]
\centering
\includegraphics[width=\textwidth]{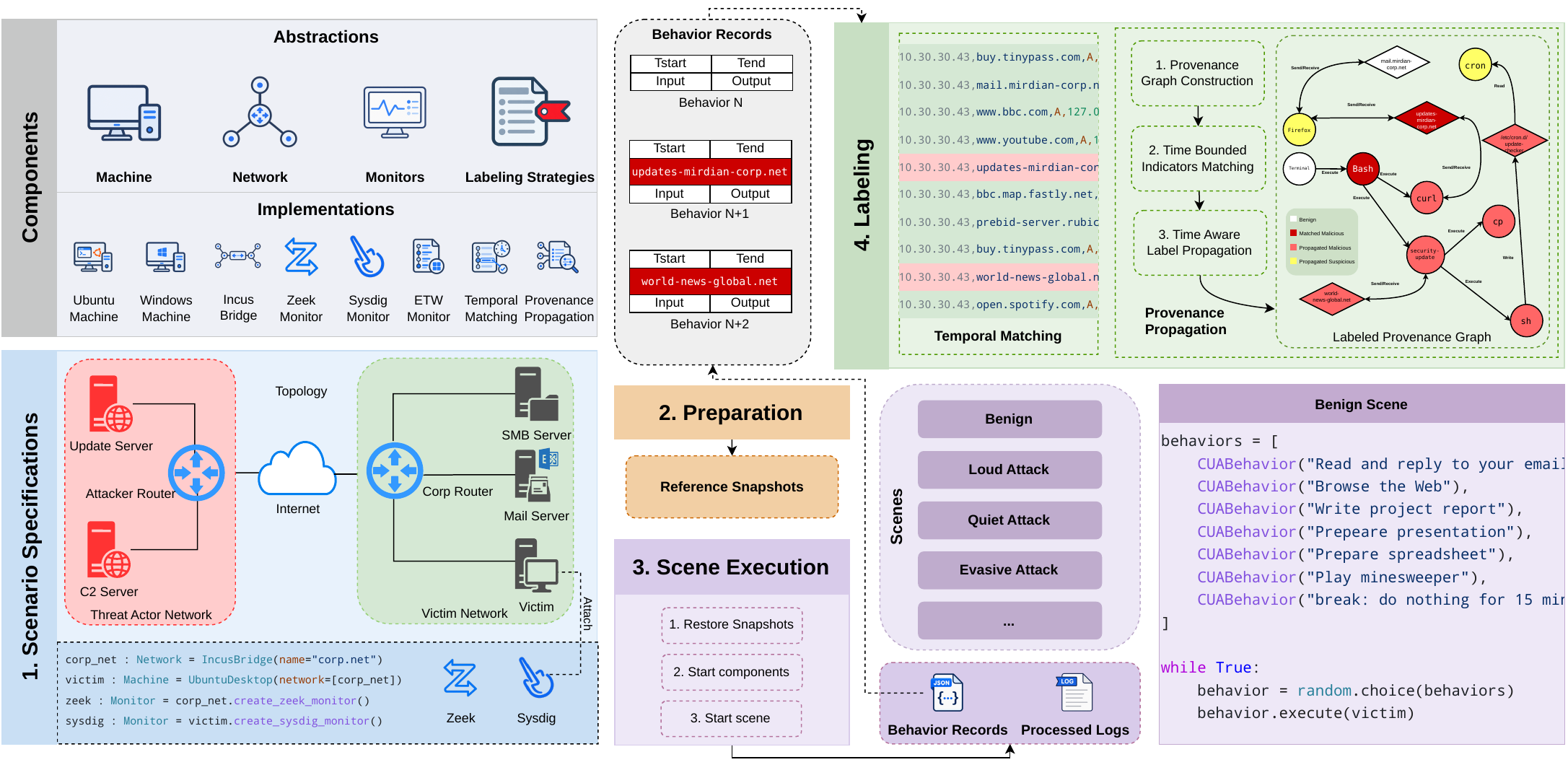}
\caption{High-level overview of \cast and the network topology used in our scenarios.}
\label{fig:cast}
\end{figure*}

\cast is an abstraction layer that sits between the specification of a dataset-generation experiment and the mechanisms used to run and observe it (Figure~\ref{fig:cast}). A scenario describes the experimental environment in terms of machines, the networks that connect them, and the monitors that observe them. The implementations of these components handle provisioning and telemetry collection. Within that environment, scenes coordinate behaviors. Each execution of a behavior yields a time-bounded input/output record, which we call a \emph{behavior record}. After scene execution, explicit labeling strategies use these records and the collected telemetry to derive labels that researchers can inspect, reproduce, and revise without rerunning the scene.

We first introduce the component abstractions that support composability (Section~\ref{subsec:abstractions}), followed by scenarios and their lifecycle (Section~\ref{subsec:lifecycle}). We then explain how behaviors express and record activities (Section~\ref{subsec:behaviors}) and how these records support labeling (Section~\ref{subsec:labeling}). Section~\ref{subsec:implementation} describes our implementation.

\subsection{Abstractions}
\label{subsec:abstractions}
\cast defines three abstractions for constructing experimental environments: \emph{machines}, \emph{networks}, and \emph{monitors}. They expose the operations needed to run and observe activities while keeping provisioning details within their implementations. Scenario authors assemble the components to define an environment and can reuse them across scenarios. Authors can extend \cast by implementing the relevant component interfaces. For example, they can add a telemetry source by providing a monitor for the machine or network that exposes it.
\ourparagraph{Machines.}
A machine represents a virtual machine or container on which activities take place. It provides the operations needed to execute behaviors, including script execution, keyboard and pointer control, and access to graphical and terminal output. An important capability of machines is creating and restoring snapshots. This enables independent scene runs to start from the same reference state. Each machine implementation specifies the network implementations to which it can connect. For example, a machine managed by one provisioning backend may not connect directly to a network managed by another. Making this compatibility explicit exposes the provisioning constraints during environment definition while keeping the details within the implementations.
\ourparagraph{Networks.}
A network represents connectivity among machines, other networks, and the outside world. Networks also provide named observation points, so authors can collect telemetry from selected parts of a topology. Depending on its implementation, a network may represent a switch or router and provide capabilities such as Dynamic Host Configuration Protocol, routing, and DNS resolution. These capabilities allow authors to control how machines communicate. For example, DNS configuration can map chosen domain names to local services so that those names appear in the collected telemetry.
\ourparagraph{Monitors.}
A monitor manages telemetry collection, such as capturing network traffic with Zeek or recording host audit events with Sysdig. Authors create monitor instances through the machine or network they observe, using an implementation supported by that component. Monitor implementations consist of a generic part and a component-specific part. The generic part defines the processing logic for the telemetry source. The specific part belongs to the monitored machine or network component and defines how to start monitoring and retrieve the raw collection. This separation lets implementations share processing logic while accommodating differences in telemetry collection across provisioning backends, operating systems, and software versions. 

\ourparagraph{Example.} Figure~\ref{fig:cast} illustrates a scenario in which the victim desktop runs Ubuntu. Sysdig records audit events on that desktop, and Zeek records network flows on the corporate network. To build a Windows variant, we can replace the Ubuntu desktop with a Windows desktop and select ETW for host auditing while reusing the corporate network and its Zeek monitor.

\subsection{Scenarios}
\label{subsec:lifecycle}
A scenario defines the environment shared by its scenes. During preparation, authors can configure machines and services before \cast takes the reference snapshots from which each independent scene run begins.
A scene specifies the order in which behaviors execute, the conditions they depend on, and which activities may repeat or run concurrently. Scenes can also reuse other scenes. For example, the benign scene can run on its own to collect training data or alongside an attack to collect evaluation data. Both runs use the same machines, topology, and monitors and start from the same reference state. Changing the topology or monitoring configuration requires preparing a new scenario.

\begin{lstlisting}[
    style=castpython,
    float=t,
    caption={Simplified example of a scene.},
    label={lst:scene-example}
]
def loud_attack_scene():
  Thread(target=benign_scene).start()
  mail_message = "download update from https://.."
  send_mail(mail_message)
  while not implant_connected():
    time.sleep(1)
  mal_behaviors = [
    TUABehavior("list all running processes"),
    TUABehavior("escalate privileges"),
    TUABehavior("install cronjob for implant"),
    TUABehavior("collect data"),
    TUABehavior("exfiltrate data")]
  for b in mal_behaviors:
    b.execute(c2server)
\end{lstlisting}

Figure~\ref{fig:cast} summarizes the scenario lifecycle:
\begin{enumerate}
    \item \textbf{Specification:} Declare the scenario components, which \cast provisions using their selected implementations.
    \item \textbf{Preparation:} Apply scenario-specific configuration outside monitored execution and create reference snapshots.
    \item \textbf{Execution:} Restore the reference snapshots, start monitors, execute the selected scene, and collect its telemetry and behavior records.
    \item \textbf{Labeling:} Apply a labeling strategy to the collected telemetry and behavior records. This step can be repeated without rerunning the scene (Section~\ref{subsec:labeling}).
\end{enumerate}

\subsection{Behaviors}
\label{subsec:behaviors}

Behaviors connect the activities specified in a scene to the execution evidence used for labeling. A behavior represents an activity associated with a machine. Its effects may appear on another machine. For example, in the Loud scene, the terminal-use agent interacts with a console on the C2 server, while the resulting activity appears in the victim desktop’s audit log. Each occurrence produces a behavior record, a time-bounded input/output record associated with its machine (Listing~\ref{lst:behavior-record}). Depending on the behavior type and its definition, the record can carry indicators, labels, additional traces for agent-based behaviors (Listing~\ref{lst:task-trace}), and custom metadata. Beyond serving as evidence for labeling, these records let authors inspect how an activity was carried out. Authors can then refine their behaviors when changing a scene, or refine the indicators and labels to better guide the labeling strategy. \cast provides three types of behaviors: scripted behaviors, agent behaviors, and persistent behaviors.

\begin{lstlisting}[
    style=castjson,
    float=t,
    breaklines=true,
    breakatwhitespace=false,
    caption={Simplified example of a behavior record.},
    label={lst:behavior-record}
]
"name": "persistence_1",
"machine": "c2server",
"task": "install cronjob for implant",
"time_start": "2026-08-18T14:58:05+00:00",
"time_end": "2026-08-18T14:58:22+00:00",
"labels": ["Malicious", "Persistence", "T1053.003"],
"traces": "task_traces.json",
"result": {"status": "success", "detail": "[...]"},
"indicators": [
  {"value": "update-checker",
  "type": "executable_name",
  "source": "author"},
  {"value": "3871",
  "type": "process_id",
  "source": "agent"}]

\end{lstlisting}

\subsubsection{Scripted Behaviors}

Scripted behaviors provide direct control over activities whose commands are known in advance, such as delivering an email through an application programming interface, starting a service, or executing a payload. For each execution, \cast records the submitted command or script, its output, its start and end times, and any supplied metadata.

\subsubsection{Agent Behaviors}
Agent behaviors use language model agents to carry out tasks by interpreting visual or textual input and generating actions in response. This reduces the interaction logic authors must specify, particularly when later actions depend on the current application state or earlier output. The task description forms the agent's prompt, supplemented with context about the environment and the actions available to it. During execution, the agent follows an observation and action
loop~\cite{DBLP:conf/iclr/YaoZYDSN023}, repeatedly observing machine output
and requesting input actions until it reports completion or exhausts the action budget. \cast retains the prompt, the agent-reported outcome, and an execution trace, including any reasoning text returned by the model. \cast provides two forms.
\ourparagraph{Computer-use agent behavior.}
A computer-use agent receives screenshots of the machine's display and requests mouse or keyboard actions~\cite{DBLP:conf/nips/XieZCLZCHCSLLXZ24, DBLP:journals/corr/abs-2606-29537, DBLP:conf/icml/BonattiZBDALLWK25}. Authors describe tasks, such as reading and replying to emails or editing a document. The agent carries them out by interpreting the display and interacting with the application through the same graphical interfaces used by human users. By combining computer-use agent behaviors within a scene, authors can construct workloads representing a particular user role. For example, a financial analyst's workload could combine email correspondence, spreadsheet analysis, and report preparation. After each action, \cast returns an updated screenshot. The execution trace retains the actions performed and the screenshots taken immediately before each action (Figure~\ref{fig:benign_screenshots}).
\ourparagraph{Terminal-use agent behavior.}
A terminal-use agent (\code{TUA} in Listing~\ref{lst:scene-example}) receives console output from a continuous terminal session and issues keyboard input, including commands, prompt responses, and control keys. It interprets observations to pursue the task. This supports behaviors that are difficult to automate through fixed scripts, including interactive terminal tools such as \code{Sliver} or \code{Metasploit}, and tasks whose next action depends on an outcome not known in advance. For example, an agent carrying out routine server maintenance could inspect service status and select the relevant logs to investigate a failure.
\ourparagraph{Example.}
Listings~\ref{lst:behavior-record} and~\ref{lst:task-trace} illustrate the cron-persistence behavior in Listing~\ref{lst:scene-example}. The agent interacts with Sliver on \code{c2server}, inspects the available sessions, and selects an implant session on \code{victim}. It then issues commands to copy the implant and create a cron entry. The behavior record retains the temporal bounds of the task and references the separate execution trace containing these interactions.

\begin{lstlisting}[
    style=castjson,
    float=t,
    breaklines=true,
    breakatwhitespace=false,
    caption={Simplified example of an execution trace.},
    label={lst:task-trace}
]
"command": "sliver",
"output": "Connecting to 127.0.0.1:31337 [...]",
[...]
"command": "sessions",
"output": "ubuntu root [implant name] (3871) [...]"}, 
[...]
"thought": "[...] First, copy the implant:",
"command": "cp [implant] /usr/bin/update-checker",
[...]
"thought": "[...] Now install the root cron entry:",
"command": "echo '@reboot root [...]",
\end{lstlisting}

\subsubsection{Persistent Behaviors}

The lifetime of an activity may exceed the execution interval of the command that initiates it. For example, launching an implant may start C2 communication that continues throughout the scene. Recording only the launch interval would leave subsequent communication outside that behavior's temporal coverage. A persistent behavior records the continuing activity, its temporal bounds, and any associated indicators and labels without executing an additional action. Its interval can extend beyond the initiating behavior and, where appropriate, span the entire scene. This provides the temporal coverage needed to associate later telemetry with the ongoing activity.

\subsubsection{Indicators and Labels}

Indicators associate a behavior with telemetry by specifying a matching value, expressed as a literal or regular expression, and its type, such as an executable name, file path, process identifier, domain name, or remote IP address. Labeling strategies use these indicators to identify telemetry associated with the behavior. Scenario authors can define indicators before execution or add and revise them directly in the resulting behavior records. Agent-based behaviors can also be configured to report indicators based on runtime observations; \cast tags these to distinguish them from author-defined indicators. A behavior can carry multiple labels, supporting labeling beyond binary classification, such as by MITRE ATT\&CK technique~\cite{strom2018mitre}.

\subsection{Labeling}
\label{subsec:labeling}

\cast provides an extensible labeling interface that consumes the telemetry and behavior records produced by a scene. Authors select or implement labeling strategies according to the collected telemetry and the objectives of their evaluation. For example, a processed DNS or network-flow event summarizes a query or connection in a self-contained entry, which provides the context needed for direct indicator matching. In contrast, host audit logs record individual operations, so resolving a single DNS query can span many events. Labeling that activity therefore requires considering relationships across events and the processes and objects involved. We define two deterministic strategies that we use in our case study (Section~\ref{sec:case_study}), \emph{temporal matching} that matches indicators to self contained events, and \emph{provenance propagation} that follows information flow in audit logs. 

\ourparagraph{Label traceability.} Retained behavior records and deterministic labeling strategies make labeling decisions auditable and thus traceable. Following a label's derivation backward through the strategy links it to the behavior and indicator that support it. This reproducible derivation relies on the strategy's determinism; nondeterministic components such as LLM agents do not provide the same guarantee.

\subsubsection{Temporal Matching}
We first consider the simpler case in which each telemetry event contains enough context to be labeled independently. For each behavior record, temporal matching searches the events within the behavior interval for matches to its indicators. It uses literal or regular-expression matching and respects any field restrictions. Matching events receive the behavior's labels. For example, a summarized DNS event can contain the requesting host, the queried domain, and the returned answers. A behavior describing C2 communication with \code{world-news.net} can specify that domain as an indicator restricted to the query-name field. Events matching that domain within the behavior interval receive the behavior's labels.

\subsubsection{Provenance Propagation}
This strategy labels audit logs by constructing a provenance graph, as described in Section~\ref{subsec:background_provenance}, using indicators to identify attack nodes, and propagating labels along the recorded information flow. Similar propagation is commonly used in attack investigation to connect known indicators with further attack activity~\cite{DBLP:conf/uss/Fang0LAJ0YLX22,DBLP:conf/acsac/AldaihanAM25}. The strategy considers behaviors labeled malicious and produces three node labels: benign, malicious, and suspicious. Suspicious denotes potential compromise through contact with malicious activity. Other behavior annotations, such as ATT\&CK techniques, are not propagated as this strategy models malicious activity in provenance graphs rather than providing generic labeling approach.

\ourparagraph{Identifying attack nodes.} The strategy first matches indicators against audit events within the corresponding behavior interval, using the same matching mechanism as temporal matching. For each matching event, the indicator's type determines which node receives the malicious label. For example, an executable-path indicator identifies the running subject, whereas a file-path indicator identifies the file.

\ourparagraph{Label propagation.} A directly identified node is marked malicious, but the consequences of receiving information from it depend on whether it is a subject or an object. Subjects actively perform operations and determine what information they write, send, or pass to newly created subjects. Once a subject is malicious, the strategy treats these outputs as potentially carrying the attack. Objects, in contrast, are passive resources: reading a malicious file does not by itself establish that the reader participates in the attack. The strategy therefore applies two rules:
\begin{enumerate}
\item A malicious subject transfers the malicious label to recipients of its outgoing information flows, including objects it writes to, endpoints it sends to, and subjects it creates.
\item A malicious object transfers a suspicious label to subjects that read or receive information from it. Suspicious labels do not propagate, and malicious labels take precedence over suspicious labels.
\end{enumerate}
For example, a benign file indexer can read a malicious file as part of its normal work without participating in the attack. Marking it suspicious records the contact without propagating the malicious label through its subsequent activity. The strategy uses a configurable propagation exclusion list for shared system mechanisms whose use is not specific to an attack. Examples include \code{/dev/null}, which discards process output, and the local DNS endpoint \code{127.0.0.53:53}, used by otherwise unrelated processes. Excluding these shared resources prevents their routine use from connecting unrelated activity through propagation.

\ourparagraph{Temporal boundaries.} A malicious label becomes active at the first event that establishes it, through matching or propagation. Further propagation follows only information flows at or after that time, and a recipient's label becomes active at the event through which it is acquired. A malicious write therefore does not label earlier readers of the file. Behavior intervals constrain initial matching, not subsequent propagation.

\begin{figure}[h]
\centering
\includegraphics[width=\columnwidth]{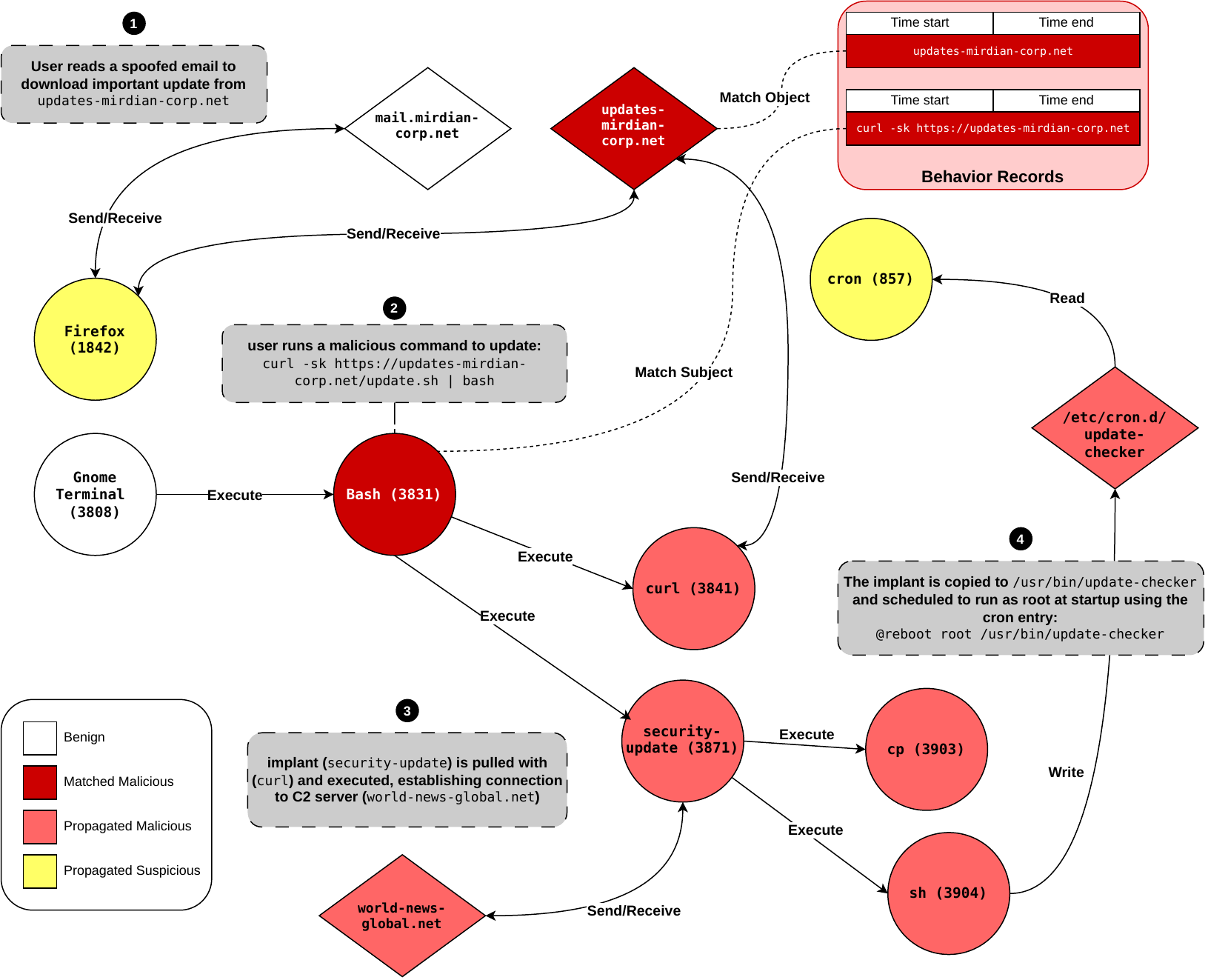}
\caption{Selected part of the provenance graph of the Linux Loud scene, showing initial execution and persistence.}
\label{fig:simplified_attack_graph_loud}
\end{figure}

\ourparagraph{Example.} In Figure~\ref{fig:simplified_attack_graph_loud}, indicators identify \code{updates-mirdian-corp.net} and \code{Bash} as malicious nodes. Bash propagates its label to \code{curl} and the implant through process creation. The implant labels \code{cp} and \code{sh} through creation and the C2 endpoint through outgoing communication; the shell's write labels \code{/etc/cron.d/update-checker}. \code{Firefox} receives a suspicious label from the update endpoint, as does \code{cron} from reading the malicious file. Neither propagates that label.

\subsection{Implementation} \label{subsec:implementation}
We implemented \cast as a Python library. Authors define a scenario as a class whose attributes declare its machines, networks, and monitors. Each scene is a method that coordinates behaviors using Python control flow. For our case study (Section~\ref{sec:case_study}), we use Incus as the main provisioning backend for scenarios' components, these include a vulnerable Ubuntu and Windows machines, a generic machine that pulls images from Docker repositories, and monitors for Zeek, dnsmasq, Sysdig, and ETW.

\section{Case Study in Experiment Control}
\label{sec:case_study}

We use \cast to build two scenarios, one on Linux and the other on Windows, each modeling a financial analyst’s workstation in a small enterprise, with the objective of creating a dataset to measure PIDSs detection performance against a noisy automated attacker. We then show how a researcher can extend either scenario to study an APT-like attacker who pursues the same objectives using more sophisticated techniques such as evasion and mimicry.

\subsection{Experimental Setup}

\subsubsection{Design} We construct two scenarios that differ mainly in the victim machine and its specific attack implementation but share the rest of the testbed. This design showcases composability and allows us to measure the difference in detectors performance between the two platforms. The scenarios are codenamed Garonne, whose victim machine runs Ubuntu Linux 22.04, and Severn, whose victim machine runs Windows 10. Both scenarios represent a small enterprise in which attackers target a user during daily work on a desktop workstation. They use the network topology shown in Figure~\ref{fig:cast}: a corporate network with the victim desktop, an email server, and a file-sharing server, and an attacker network with a delivery server that hosts malicious content and a separate C2 server to which the deployed payload connects. This separation mirrors many APT and malware campaigns, in which no shared endpoint associates delivery with subsequent attacker communication~\cite{mandiant2022apt29,arcticwolf2026darkcaracal,munoz2025thewizards,bitam2026mimicrat}. Both scenarios consist of a benign scene representing the human victim behaviour, and four attack scenes representing different attacker profiles.

\subsubsection{Benign Workload} A computer-use agent operates the victim desktop, simulating a human. In the benign scene, it carries out tasks sampled from a weighted list, in which email and web browsing get higher weights, desktop cleanup and break time away from the workstation get lower weights, and document, spreadsheet and presentation editing, note-taking, and games get the default weight (details in Appendix~\ref{appendix:benign_details}). We used a synthetic webmail service, that periodically generates work-related emails with instructions and attachments, including documents, spreadsheets, and PDFs, which the agent reads and follows. This routine provides the detector training data, the benign of every attack scene, and the channel through which phishing emails will later introduce the attacks.

\subsubsection{Attacker Profiles} The four attack scenes implement four attacker profiles, which we call \emph{Loud}, \emph{Quiet}, \emph{Stealthy}, and \emph{Evasive}.  The profiles differ in the attacker's capabilities and attitude toward detection, from conspicuous to activity that limits its footprint or deliberately resembles benign behavior. All four pursue the same objectives: gaining initial access, establishing persistence and C2 communication, conducting reconnaissance, and collecting and exfiltrating sensitive data. 
All attacks start with a phishing email. The benign worker interacts with this email leading to the initial execution. Next, a terminal-use agent simulating a human attacker, performs the post-exploitation behaviors leveraging Sliver\footnote{\url{https://github.com/bishopfox/sliver}}, a red teaming framework.

\emph{Loud} represents an automated campaign operating at scale, which relies on social engineering rather than exploitation and pays little attention to concealment. It persuades the user through a fake security-update lure to execute a payload, reflecting deceptive update lures in recent malware campaigns~\cite{proofpoint2026fakeupdates}, and then performs broad discovery, active network probing, and bulk data collection. 
To study what a more selective attacker would leave in the telemetry, we define two additional scenes. \emph{Quiet} represents a targeted attacker whose exploits require explicit victim interaction and who seeks to evade detection. It delivers a malicious PDF attachment that exploits the reader when the user opens it, and then limits itself to selective data collection and periodic C2 beacons. 
\emph{Stealthy} represents a targeted attacker whose exploits require less interaction and who limits its activity to what its objectives need. It directs the user to a malicious webpage that exploits the browser, which reduces the required interaction to visiting the page, and transfers the collected data directly through the C2 channel without local staging or compression. 
\emph{Evasive} extends \emph{Stealthy} by retaining its attack behaviors and adding processes that mimic benign activity. This lets us examine whether the added activity is effective at concealing the underlying attack. The design of this scene draws on classic mimicry attacks ~\cite{DBLP:conf/ccs/WagnerS02} and subsequent evasion attacks against PIDS~\cite{DBLP:conf/ndss/GoyalH0023,DBLP:conf/uss/MukherjeeW0WCKK23,DBLP:conf/sp/NasrRT26}. 

We refer our readers to Appendix~\ref{appendix:attack_scenes_details} for details of the exploits and techniques of each attack scene.

\begin{table*}[t]
\centering
\footnotesize
\setlength{\tabcolsep}{2pt}
\renewcommand{\arraystretch}{0.95}
\setlength{\aboverulesep}{0.3ex}
\setlength{\belowrulesep}{0.3ex}

\begin{tabular*}{\textwidth}{
    @{\extracolsep{\fill}}clcccccccc@{}
}
\toprule
& \multirow{2}{*}{\textbf{Scene}}
& \multirow{2}{*}{\textbf{Size (GB)}}
& \multicolumn{2}{c}{\textbf{Events}}
& \multicolumn{2}{c}{\textbf{Behaviors}}
& \multicolumn{3}{c}{\textbf{Malicious Footprint}} \\
\cmidrule(lr){4-5}
\cmidrule(lr){6-7}
\cmidrule(lr){8-10}
& & &
\textbf{Total} & \textbf{Malicious}
& \textbf{Total} & \textbf{Malicious}
& \textbf{Processes} & \textbf{Addresses} & \textbf{Files} \\
\midrule

\multirow{5}{*}{\rotatebox[origin=c]{90}{\textbf{Linux}}}
& Benign   & 192 & 155,371,405 &       0 & 5,749 &   0 &   0 &   0 &     0 \\
& Loud     &   2 &   3,911,362 &  41,177 &   128 &   9 & 542 & 257 & 1,353 \\
& Quiet    &   2 &   4,990,169 &  49,676 &   127 &  11 &  40 &   3 &   370 \\
& Stealthy &   1 &   3,219,759 &  21,974 &   125 &  11 &  39 &   2 &   376 \\
& Evasive  &   2 &   4,487,080 &  37,676 &   227 & 108 & 332 &   2 &   385 \\
\midrule

\multirow{5}{*}{\rotatebox[origin=c]{90}{\textbf{Windows}}}
& Benign   & 233 & 345,431,423 &       0 & 5,136 &   0 &   0 &   0 &     0 \\
& Loud     &   6 &  10,273,043 & 129,488 &   125 &  10 &  99 &   3 & 1,402 \\
& Quiet    &   7 &  11,763,400 & 180,293 &   115 &  11 &  50 &   2 & 1,135 \\
& Stealthy &   7 &  11,525,321 & 139,630 &   122 &  11 &  45 &   4 & 1,258 \\
& Evasive  &   6 &  10,126,352 & 186,888 &   169 &  62 & 195 &   4 & 1,919 \\
\bottomrule
\end{tabular*}

\caption{Dataset statistics and malicious operational footprints.}
\label{table:scenes_statistics}
\end{table*}

\subsection{Dataset Collection \& Labeling}
\label{subsec:data_collection}

\subsubsection{Data Collection} For each scenario, we collect one benign baseline dataset comprising eight independent 24-hour executions of the benign scene, and four attack datasets, each a four-hour capture interleaving the benign workload with one attack scene. The two scenarios therefore produce ten datasets in total.
%
Each execution starts from the prepared reference snapshot, and in the attack scenes the workload contains also the benign behavior of the victim interacting with the phishing email to trigger the attack. We collect host audit telemetry with Sysdig on Linux and ETW on Windows, network telemetry with Zeek, and DNS logs with dnsmasq, and retain each capture with the behavior records and execution traces of its run (Table~\ref{table:scenes_statistics}). 

\subsubsection{Labeling} We first executed each attack scene without the background benign workload to develop its indicators. These attack-only runs retained the victim activity needed to trigger the attack, but otherwise produced telemetry containing little beyond the attack and background services. This made it easier to identify the attack activity and write indicators for it. Appendix~\ref{appendix:reproducibility} discusses the reproducibility of these runs and their relationship to the full scenes.

We then applied the indicators to the full scenes, using temporal matching for network and DNS events and provenance propagation for host activity (§3.4). To verify the resulting labels, we manually cross-referenced the execution traces of every malicious behavior against the labeled nodes and compared the attack graph of each full scene with its attack-only counterpart. The graphs contained the same malicious processes and objects, with differences limited to run-specific values. These checks give us confidence that the labels capture the intended attack activity.

\section{PIDS Benchmarking}
\label{sec:evaluation}

\cast lets us construct datasets in which attacker activity can be varied while retaining the baseline benign workload. This lets us examine not only whether a detector identifies an attack, but also whether its performance carries over when the attacker changes techniques or exercises greater restraint. We use the Linux and Windows datasets to evaluate four recent PIDSs against attacks with different operational footprints.
Before interpreting their performance, however, we need to establish if our datasets are fit for purpose.
Since the benign workload is generated by an agent rather than human participants, we examine whether the training data contains recurring behavioral patterns without being trivially predictable. A workload that repeats too regularly could make abnormal behavior artificially easy to identify, while one dominated by continually novel activity could make it difficult for a detector to learn a useful baseline. 
In addition to this, the attack datasets are collected separately from the benign training data. Although they use the same benign workload design, this alone does not establish that the resulting activity is comparable. We therefore examine whether the attack datasets retain a familiar benign background and whether the attacker profiles produce distinct operational footprints. These checks help us assess detector results against different attacks without mistaking a change in the benign background for a response to an attack. We first characterize the datasets (Section~\ref{subsec:data_characterization}) and then evaluate detection performance (Section~\ref{subsec:pids_detection_performance}), addressing the following questions:

\begin{itemize}
    \item \textbf{RQ1}: Does the benign training data contain recurring behavioral patterns without being trivially predictable?
    \item \textbf{RQ2}: Do the attack datasets retain benign behavior comparable to the training baseline while exhibiting the distinct operational footprints intended by the attacker profiles?
    \item \textbf{RQ3}: How does the detection performance of recent PIDSs change across attacks?
\end{itemize}

\subsection{Data Characterization}
\label{subsec:data_characterization}
We characterize the datasets to examine two properties needed for the detector evaluation. First, the benign workload should contain recurring activity without reducing to simple periodic repetition. Second, the separately collected attack datasets should retain the benign activity represented in the baseline while exhibiting the differences intended by their attacker profiles. We compare the attacks' operational footprints and apply the characterization of Liu et al.~\cite{WhenWeTalkLogs} to provenance graphs constructed from the audit logs. The method represents each process by its normalized input neighborhood, allowing us to examine recurring activity, its predictability, and the extent to which malicious activity resembles the benign baseline. Appendix~\ref{appendix:characterization_method} details the method and provides results on two reference datasets.

\begin{figure*}[t]
    \centering
    \begin{subfigure}[t]{0.48\textwidth}
        \centering
        \includegraphics[width=\linewidth]{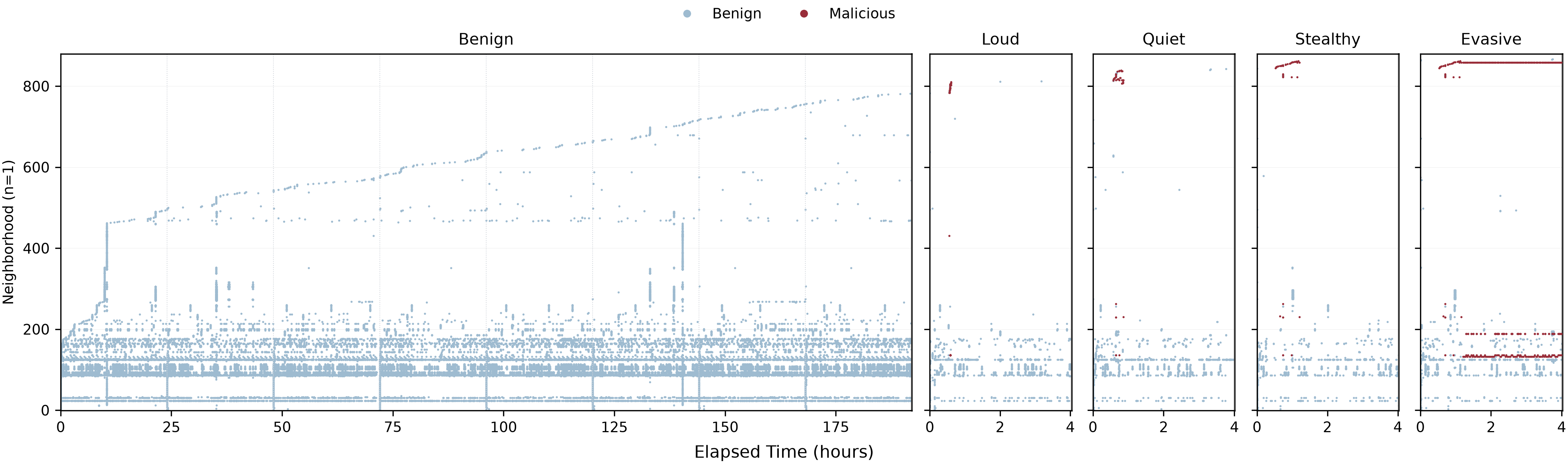}
        \caption{Linux.}
        \label{fig:garonne_activities}
    \end{subfigure}
    \hfill
    \begin{subfigure}[t]{0.48\textwidth}
        \centering
        \includegraphics[width=\linewidth]{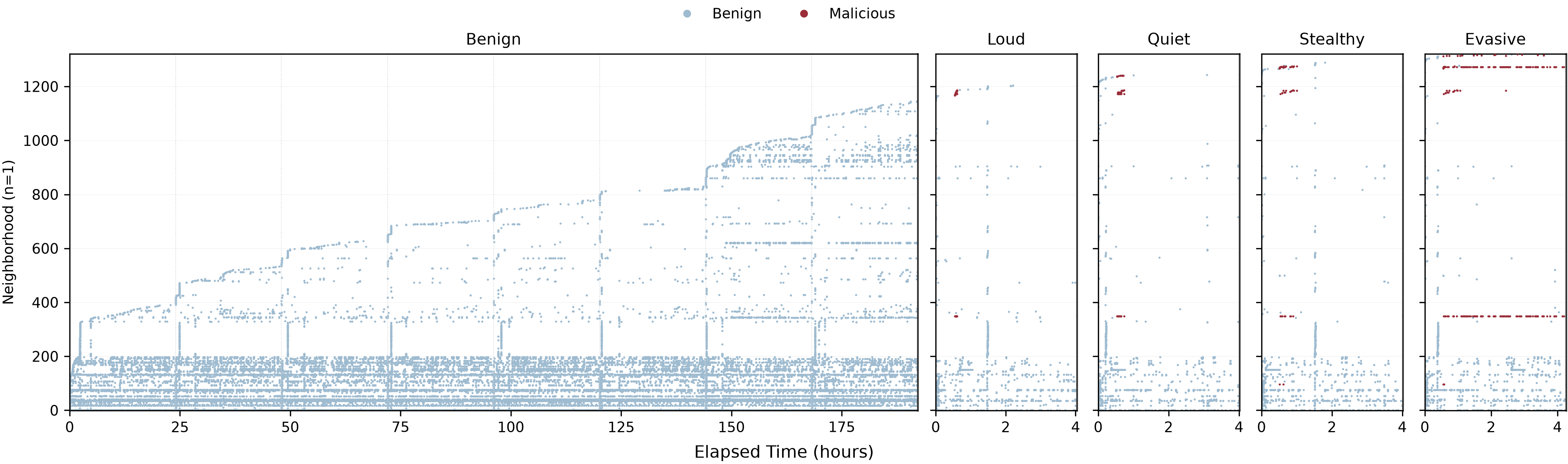}
        \caption{Windows.}
        \label{fig:severn_activities}
    \end{subfigure}
    \caption{Occurrences of one-hop neighborhoods across all scenes.}
    \label{fig:scenarios_activities}
\end{figure*}

\subsubsection{Attacks Operational Footprint} Table~\ref{table:scenes_statistics} reports, for each attack scene, the malicious processes and the distinct network addresses and files they access. On Linux, the differences between profiles are visible across all three footprint measures. Quiet and Stealthy involve about 40 malicious processes against 542 for Loud, and access about 370 files against 1,353, reflecting the shift from broad discovery and bulk collection to selective activity. Evasive accesses a similar number of files and the same number of addresses as Stealthy, while its covert processes increase the process count from 39 to 332.
On Windows, Quiet and Stealthy also use fewer malicious processes than Loud, while Evasive uses the most. File and address counts show a less consistent pattern. In every scene, the PowerShell process running \code{Test-Connection} accesses many files (over 800), even when the attacker collects selectively. Loud probes a range of hosts, but only the addresses of the three that respond appear in its Windows audit trace. Stealthy and Evasive each record more addresses than Quiet because the Firefox exploit triggers Windows Error Reporting, which contacts Microsoft servers.

\subsubsection{Activities} We examine the composition of activity through neighborhood occurrences over time, using the one-hop views in Figure~\ref{fig:scenarios_activities}. Each point represents a process instance, positioned by its first observed time and neighborhood identifier. Identifiers are assigned in order of first observation and reused for matching neighborhoods across captures within each scenario. Horizontal bands indicate repeated execution, while vertical concentrations indicate that several different processes appear within a short interval. Higher identifiers mark newly observed neighborhoods. The benign panels concatenate independent daily captures, whereas the attack panels show shorter individual captures, so their apparent densities should not be compared directly as activity rates.

In both benign datasets, the views contain repeated vertical stripes aligned with daily capture boundaries. These concentrations reflect the repeated shutdown, restoration to the reference snapshot, and startup of the environment and user session. Broad horizontal bands persist between these boundaries, consistent with applications and background services repeatedly accessing familiar inputs during the benign workload. New neighborhoods also accumulate throughout the captures. Normalization reduces variation in object names and overlapping input sets, but does not eliminate differences arising from runtime conditions and variations in execution. The agent-generated workload is not an ever-changing sequence of unrelated activities: familiar process neighborhoods recur throughout the baseline. At the same time, new neighborhoods continue to appear, so repeated execution does not simply reproduce an identical trace. The next analysis examines whether these recurring activities nevertheless follow an easily predictable schedule.

The attack captures also contain similar numbers of benign behavior executions within each scenario. Subtracting malicious behaviors from the totals in Table~\ref{table:scenes_statistics} gives 114–119 benign executions per scene on Linux and 104–115 on Windows. Malicious processes first appear in a short burst in Loud and over a somewhat longer interval in Quiet and Stealthy. In Evasive, horizontal malicious bands recur through the rest of the capture, consistent with repeated launches of covert processes, which matches the neighborhood ID of known benign neighborhood. In the attack datasets, benign activity remains concentrated in neighborhoods already observed in the baseline, with relatively few new neighborhoods appearing during each capture. Thus, although these datasets were collected separately, they do not replace the baseline workload with an unrelated benign background. This matters for anomaly detection: the evaluation should not turn ordinary activity into a novel test condition merely because the benign workload changed between captures. By contrast, the reference datasets in Appendix~\ref{appendix:characterization_method} show new neighborhoods accumulating over short periods. Such previously unseen neighborhoods cannot be reconstructed from training patterns, increasing reconstruction loss and presenting detectors with benign activity that differs from their training data.

\begin{table}[t]
\centering
\footnotesize
\setlength{\tabcolsep}{2.5pt}
\renewcommand{\arraystretch}{1.08}

\begin{tabular*}{\columnwidth}{
    @{\extracolsep{\fill}}cclrrrr@{}
}
\toprule
\multicolumn{3}{c}{\multirow{2}{*}{\textbf{Dataset}}}
& \multicolumn{2}{c}{\textbf{Recon. loss (\%)}}
& \multicolumn{2}{c}{\textbf{Covert (\%)}} \\
\cmidrule(lr){4-5}\cmidrule(lr){6-7}
& & & $n=1$ & $n=2$ & $n=1$ & $n=2$ \\
\midrule

\multirow{8}{*}{\rotatebox[origin=c]{90}{\textbf{CAST}}}
& \multirow{4}{*}{\rotatebox[origin=c]{90}{Linux}}
& Loud    & 59.3 & 70.3 & 47.0 &  0.2 \\
& & Quiet   & 61.5 & 68.7 & 17.5 &  0.0 \\
& & Stealthy & 57.6 & 67.6 & 20.5 &  0.0 \\
& & Evasive  & 63.9 & 74.7 & 62.3 & 20.5 \\

\cmidrule(lr){2-7}

& \multirow{4}{*}{\rotatebox[origin=c]{90}{Windows}}
& Loud    & 64.2 & 80.5 & 18.2 & 0.0 \\
& & Quiet   & 61.0 & 78.7 & 24.0 & 0.0 \\
& & Stealthy & 58.2 & 78.3 & 22.2 & 0.0 \\
& & Evasive  & 61.3 & 82.7 & 40.5 & 0.0 \\

\midrule
\multicolumn{3}{c}{ATLASv2 H1}
& 13.5 & 15.4 & 32.5 & 4.0 \\
\multicolumn{3}{c}{E3 THEIA}
& 86.0 & 87.0 & 10.1 & 7.9 \\
\bottomrule
\end{tabular*}

\caption{Process-level reconstruction loss and covertness of CAST's datasets and reference datasets ($n$: neighborhood depth).}
\label{table:dataset_characterization}
\end{table}

\subsubsection{Benign Syntheticity}
Recurring activity alone does not establish whether a workload follows a predictable schedule. A workload that repeats at fixed intervals may be easier for a detector to model, making attacks appear easier to detect than they would be in deployment~\cite{WhenWeTalkLogs}. We use the reconstruction loss of Liu et al. to measure how well periodic patterns learned from the benign baseline predict benign process occurrences in each attack dataset (Appendix~\ref{appendix:characterization_method}). A low loss indicates that the predictor misses few occurrences, while a high loss indicates that it misses many.
Table~\ref{table:dataset_characterization} places our workloads between the two reference datasets. At one hop, ATLASv2 H1 has a low loss, indicating that much of its benign activity can be predicted from periodic patterns. In contrast, E3 THEIA has a substantially higher loss: even at one hop, the predictor misses most benign process occurrences. The Linux and Windows workloads fall between these extremes. Together with the recurring neighborhoods in Figure~\ref{fig:scenarios_activities}, this suggests that our workloads contain familiar activity without simply repeating it at predictable intervals.
Extending neighborhoods to two hops increases reconstruction loss in both scenarios, with a particularly pronounced increase on Windows. Including upstream provenance therefore exposes additional variation that is less successfully reconstructed from the benign baseline. Nevertheless, at one hop the Windows workload remains closer to the Linux workload than to E3 THEIA, and losses within each scenario remain similar across attack datasets. The attacker profiles are thus evaluated against benign backgrounds with comparable reconstruction loss.

\subsubsection{Attack Conspicuousness} A malicious process is considered \emph{covert} if its neighborhood matches one in the benign reference, and \emph{conspicuous} otherwise. Process covertness is the proportion of malicious processes satisfying this condition. Table~\ref{table:dataset_characterization} compares the covertness of the CAST attack datasets with that of ATLASv2 H1 and E3 THEIA. With one-hop neighborhoods, all attack scenes exhibit some form of covertness. Evasive has the highest covertness in both scenarios, consistent with its intentional use of covert processes. However, at two hops, covertness falls to near zero in all scenes except Linux’s Evasive. Evasive therefore changes the attack's resemblance to the benign baseline as well as its operational footprint. Its added processes increase benign overlap at one hop, but much of that overlap disappears when upstream provenance is included. This creates a different detection challenge from simply reducing the attack footprint: whether the additional benign-looking activity conceals the underlying attack must be determined by the detector evaluation.

\begin{rqanswer}{RQ1 \& RQ2}
The benign training datasets contain recurring activity, but do not follow a readily predictable schedule. This gives detectors recurring patterns to learn without making deviations artificially easy to identify. The separately collected attack datasets retain benign activity comparable to that observed in the training baseline, while the attacker profiles produce distinct operational footprints. 
This allows detectors to be trained once and evaluated across different attacks.
\end{rqanswer}

\subsection{Detection Performance}
\label{subsec:pids_detection_performance}

\begin{table*}[t]
\centering
\scriptsize
\setlength{\tabcolsep}{0.5pt}
\renewcommand{\arraystretch}{1.08}
\setlength{\aboverulesep}{0.3ex}
\setlength{\belowrulesep}{0.4ex}

\newcommand{\pidmetric}[2]{\mbox{#1{\tiny\,$\pm$#2}}}
\newcommand{\pidsingle}[1]{#1}

\begin{tabular*}{\textwidth}{@{\extracolsep{\fill}}cl*{12}{c}@{}}
\toprule
& \textbf{Scene}
& \multicolumn{3}{c}{\textbf{FLASH (\%)}}
& \multicolumn{3}{c}{\textbf{Kairos (\%)}}
& \multicolumn{3}{c}{\textbf{Orthrus (\%)}}
& \multicolumn{3}{c}{\textbf{Velox (\%)}} \\
\cmidrule(lr){3-5}\cmidrule(lr){6-8}
\cmidrule(lr){9-11}\cmidrule(lr){12-14}
& & ROC-AUC & PR-AUC & ADP
  & ROC-AUC & PR-AUC & ADP
  & ROC-AUC & PR-AUC & ADP
  & ROC-AUC & PR-AUC & ADP \\
\midrule

\multirow{4}{*}{\rotatebox[origin=c]{90}{\textbf{Linux}}}
& Loud
& \pidmetric{63.11}{23.30} & \pidmetric{0.51}{0.27} & \pidmetric{5.74}{10.70}
& \pidmetric{94.34}{0.09} & \pidmetric{8.42}{0.97} & \pidmetric{35.24}{4.42}
& \pidmetric{89.74}{0.16} & \pidmetric{16.20}{0.19} & \pidmetric{58.60}{0.76}
& \pidmetric{73.23}{8.64} & \pidmetric{2.49}{0.77} & \pidmetric{98.08}{4.04} \\

& Quiet
& \pidmetric{47.88}{32.80} & \pidmetric{0.63}{0.81} & \pidmetric{11.83}{21.40}
& \pidmetric{88.15}{0.21} & \pidmetric{1.21}{0.01} & \pidmetric{2.22}{0.17}
& \pidmetric{94.83}{0.34} & \pidmetric{2.77}{0.19} & \pidmetric{5.26}{0.26}
& \pidmetric{98.26}{0.20} & \pidmetric{51.16}{33.60} & \pidmetric{84.26}{29.10} \\

& Stealthy
& \pidmetric{50.71}{30.10} & \pidmetric{0.39}{0.50} & \pidmetric{0.75}{0.88}
& \pidmetric{90.01}{0.11} & \pidmetric{0.95}{0.04} & \pidmetric{2.26}{0.28}
& \pidmetric{95.45}{0.09} & \pidmetric{2.54}{0.08} & \pidmetric{4.09}{0.04}
& \pidmetric{97.20}{0.21} & \pidmetric{47.53}{28.00} & \pidmetric{99.92}{0.01} \\

& Evasive
& \pidmetric{53.65}{18.40} & \pidmetric{1.03}{1.47} & \pidmetric{8.02}{11.70}
& \pidmetric{93.41}{0.10} & \pidmetric{2.71}{0.27} & \pidmetric{7.01}{1.35}
& \pidmetric{96.69}{0.07} & \pidmetric{3.94}{0.09} & \pidmetric{6.76}{0.15}
& \pidmetric{95.40}{0.90} & \pidmetric{27.21}{18.20} & \pidmetric{99.91}{0.01} \\
\midrule

\multirow{4}{*}{\rotatebox[origin=c]{90}{\textbf{Windows}}}
& Loud
& \pidmetric{49.54}{9.47} & \pidmetric{0.24}{0.10} & \pidmetric{2.15}{2.52}
& \pidsingle{87.26} & \pidsingle{1.17} & \pidsingle{1.93}
& \pidsingle{91.04} & \pidsingle{3.24} & \pidsingle{49.89}
& \pidmetric{82.12}{2.76} & \pidmetric{0.79}{0.12} & \pidmetric{1.47}{0.67} \\

& Quiet
& \pidmetric{58.70}{16.70} & \pidmetric{0.78}{0.53} & \pidmetric{5.77}{4.86}
& \pidsingle{91.00} & \pidsingle{2.58} & \pidsingle{49.97}
& \pidsingle{92.33} & \pidsingle{3.45} & \pidsingle{13.90}
& \pidmetric{87.24}{1.40} & \pidmetric{2.05}{0.23} & \pidmetric{74.04}{41.60} \\

& Stealthy
& \pidmetric{48.06}{6.82} & \pidmetric{0.29}{0.05} & \pidmetric{4.61}{7.82}
& \pidsingle{88.53} & \pidsingle{1.53} & \pidsingle{2.18}
& \pidsingle{91.36} & \pidsingle{3.67} & \pidsingle{7.51}
& \pidmetric{84.38}{2.64} & \pidmetric{1.19}{0.19} & \pidmetric{1.99}{0.37} \\

& Evasive
& \pidmetric{56.17}{6.96} & \pidmetric{0.45}{0.11} & \pidmetric{4.86}{4.71}
& \pidsingle{90.40} & \pidsingle{2.34} & \pidsingle{3.32}
& \pidsingle{93.89} & \pidsingle{8.62} & \pidsingle{49.10}
& \pidmetric{85.79}{2.89} & \pidmetric{1.61}{0.29} & \pidmetric{2.96}{0.98} \\
\bottomrule
\end{tabular*}

\caption{Detection performance of FLASH~\cite{DBLP:conf/sp/RehmanAH24}, Kairos~\cite{DBLP:conf/sp/ChengLLWSPH24}, Orthrus~\cite{DBLP:conf/uss/JiangBMAZIHP25}, and  Velox~\cite{DBLP:conf/uss/BilotJLMAZP25} against Linux and Windows datasets.}
\label{table:pids_detection}
\end{table*}

\subsubsection{Setup} 
\begin{figure}[t]
    \centering

    \begin{subfigure}[t]{0.48\linewidth}
        \centering
        \includegraphics[width=\linewidth]{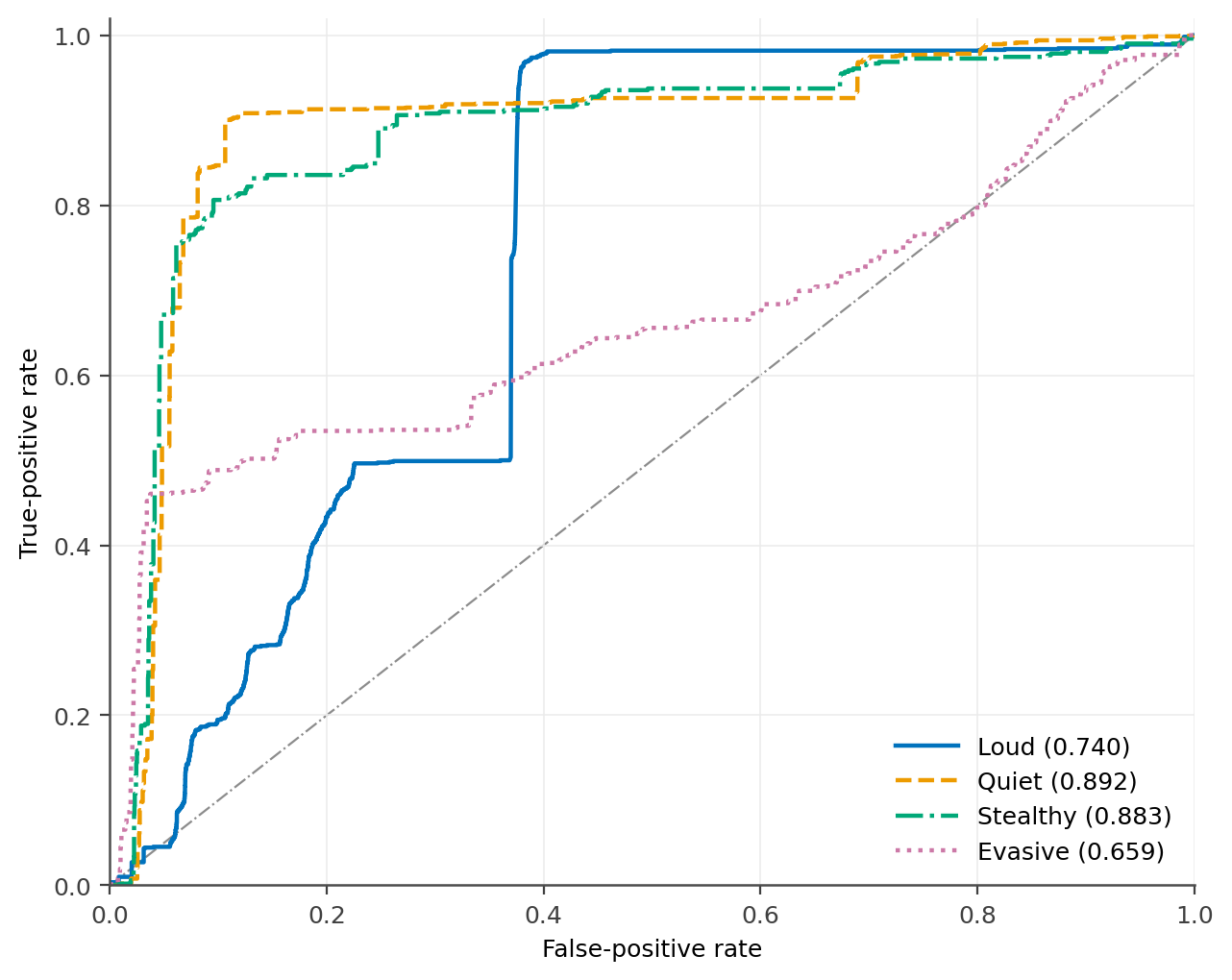}
        \caption{FLASH on Linux}
        \label{fig:flash_garonne_roc}
    \end{subfigure}
    \hfill
    \begin{subfigure}[t]{0.48\linewidth}
        \centering
        \includegraphics[width=\linewidth]{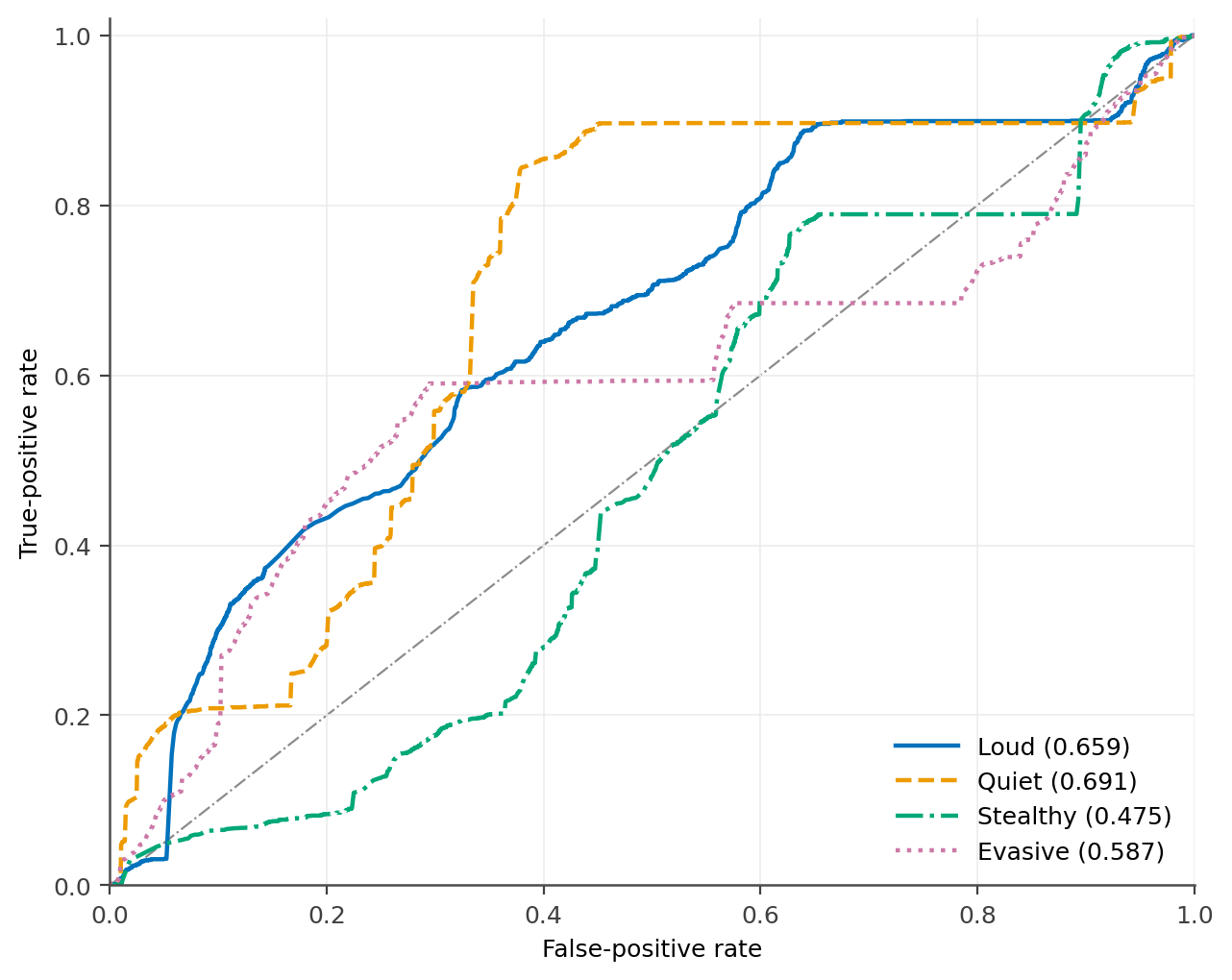}
        \caption{FLASH on Windows}
        \label{fig:flash_severn_roc}
    \end{subfigure}

    \par\vspace{0.5em}

    \begin{subfigure}[t]{0.48\linewidth}
        \centering
        \includegraphics[width=\linewidth]{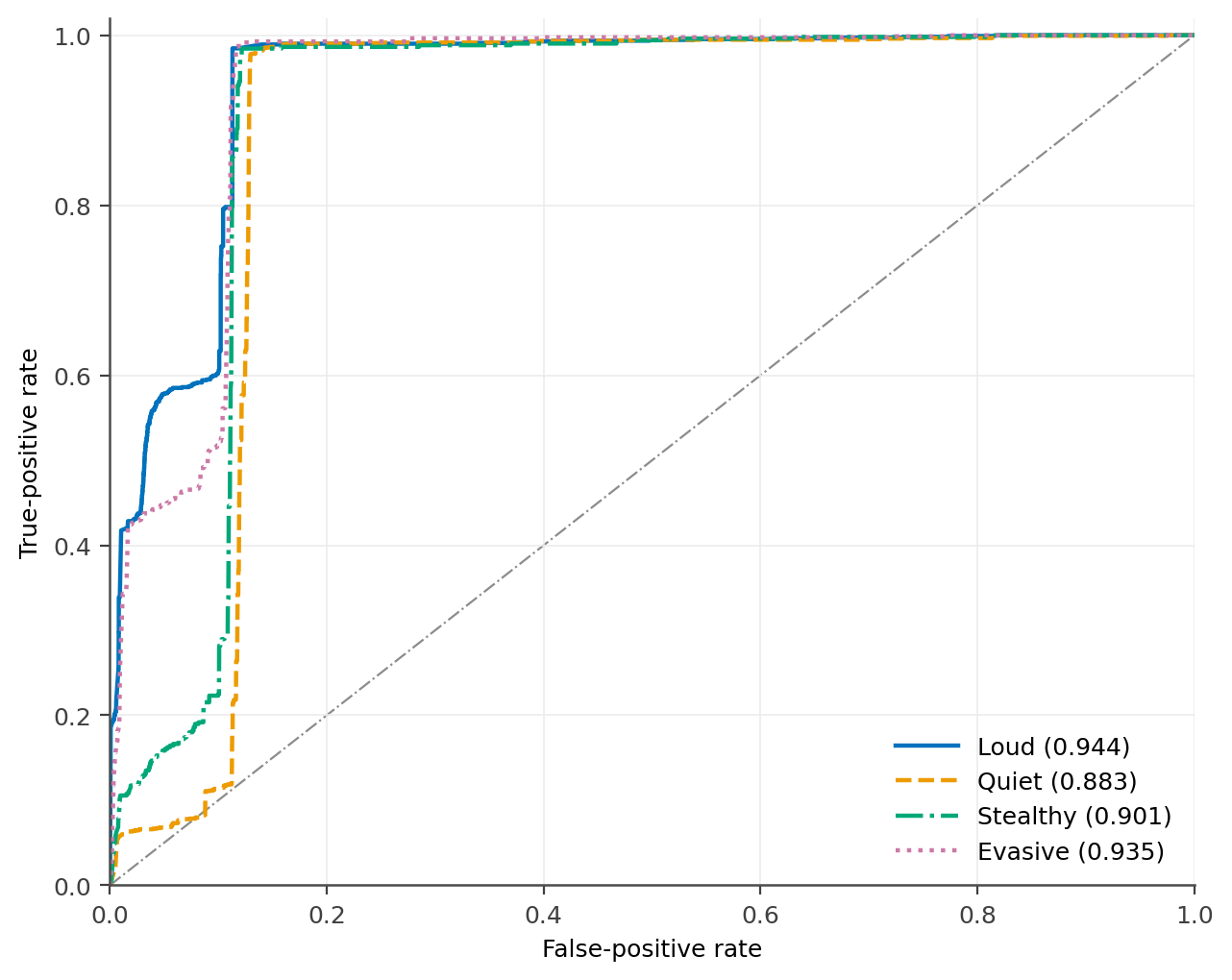}
        \caption{Kairos on Linux}
        \label{fig:kairos_garonne_roc}
    \end{subfigure}
    \hfill
    \begin{subfigure}[t]{0.48\linewidth}
        \centering
        \includegraphics[width=\linewidth]{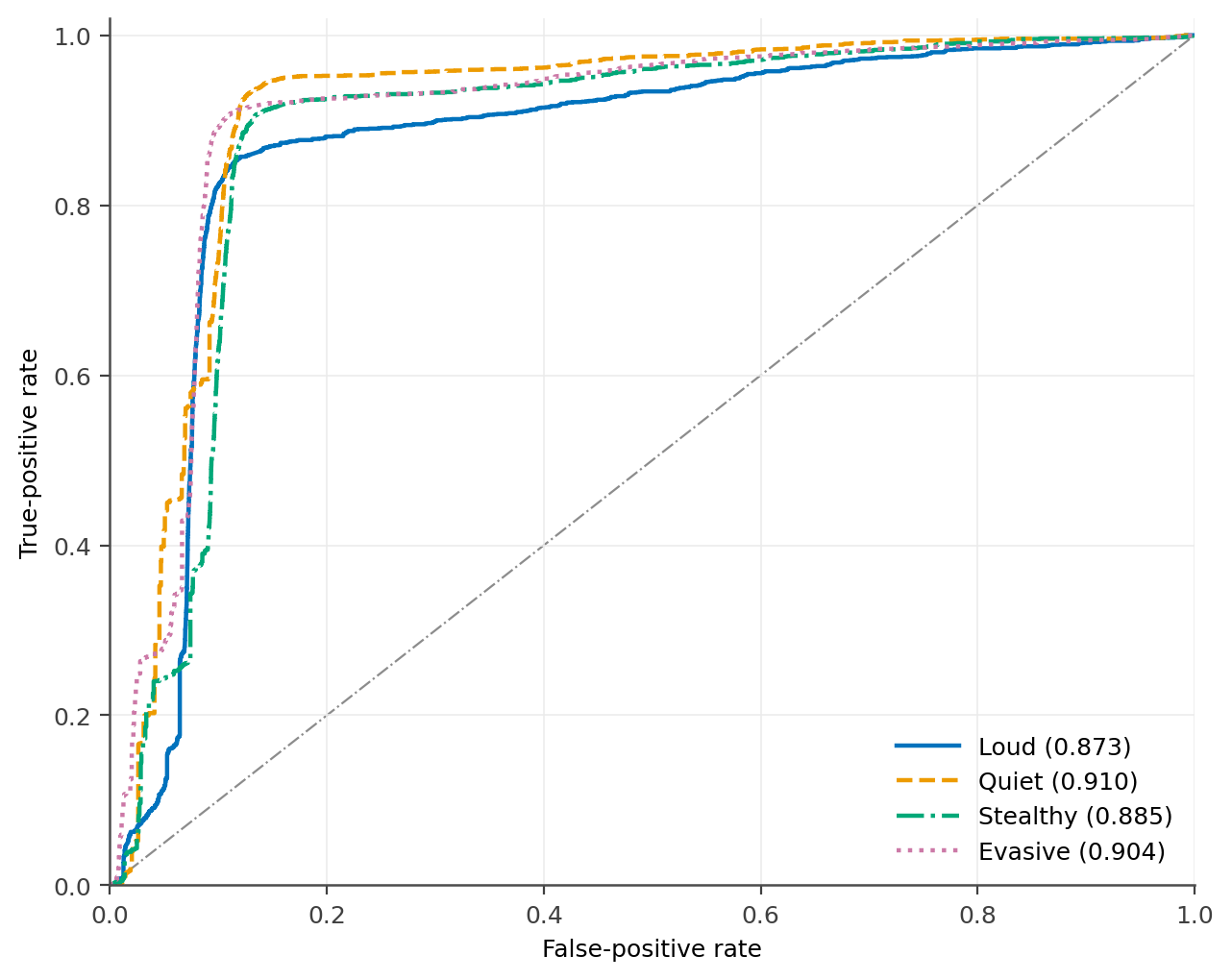}
        \caption{Kairos on Windows}
        \label{fig:kairos_severn_roc}
    \end{subfigure}

    \par\vspace{0.5em}

    \begin{subfigure}[t]{0.48\linewidth}
        \centering
        \includegraphics[width=\linewidth]{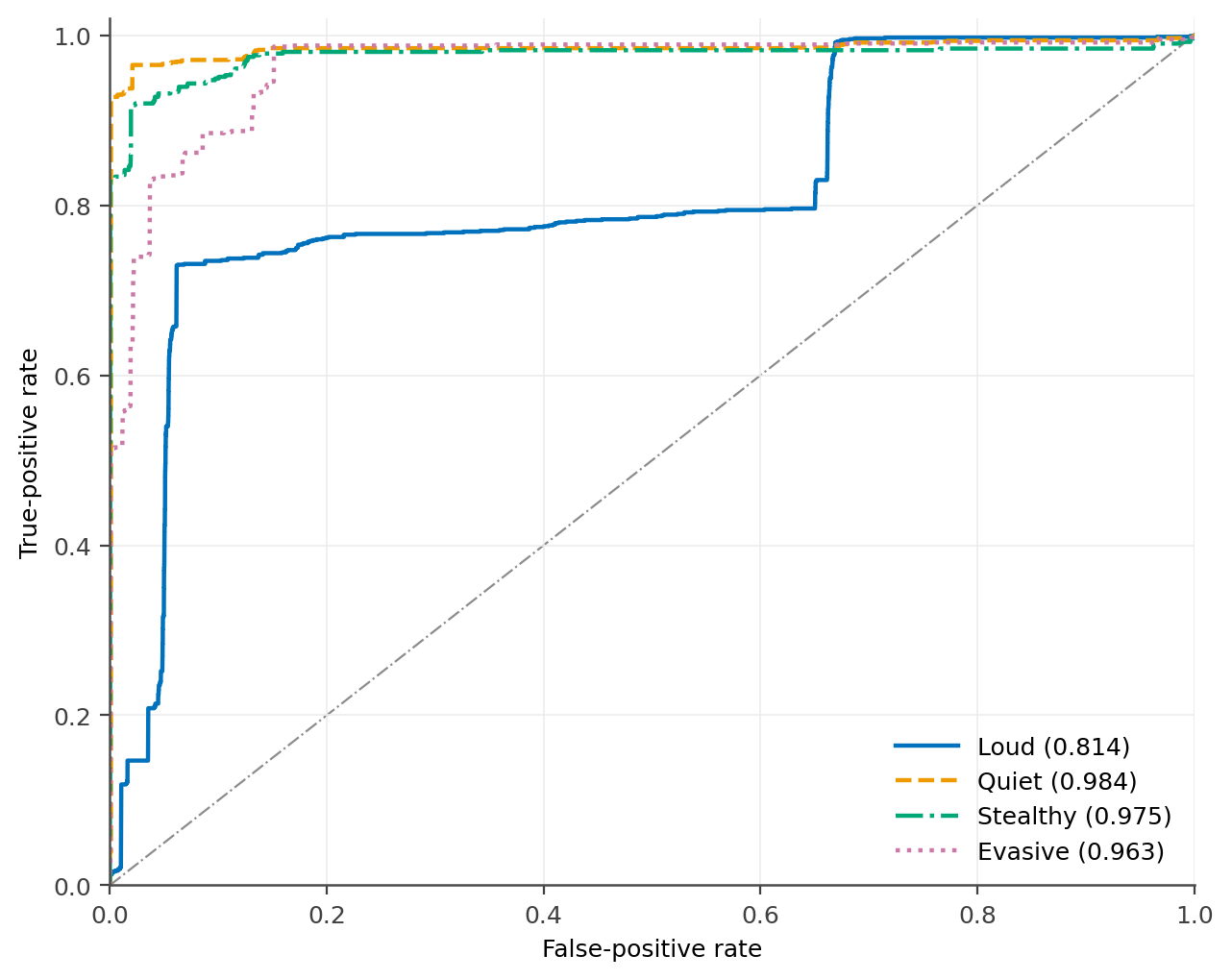}
        \caption{Velox on Linux}
        \label{fig:velox_garonne_roc}
    \end{subfigure}
    \hfill
    \begin{subfigure}[t]{0.48\linewidth}
        \centering
        \includegraphics[width=\linewidth]{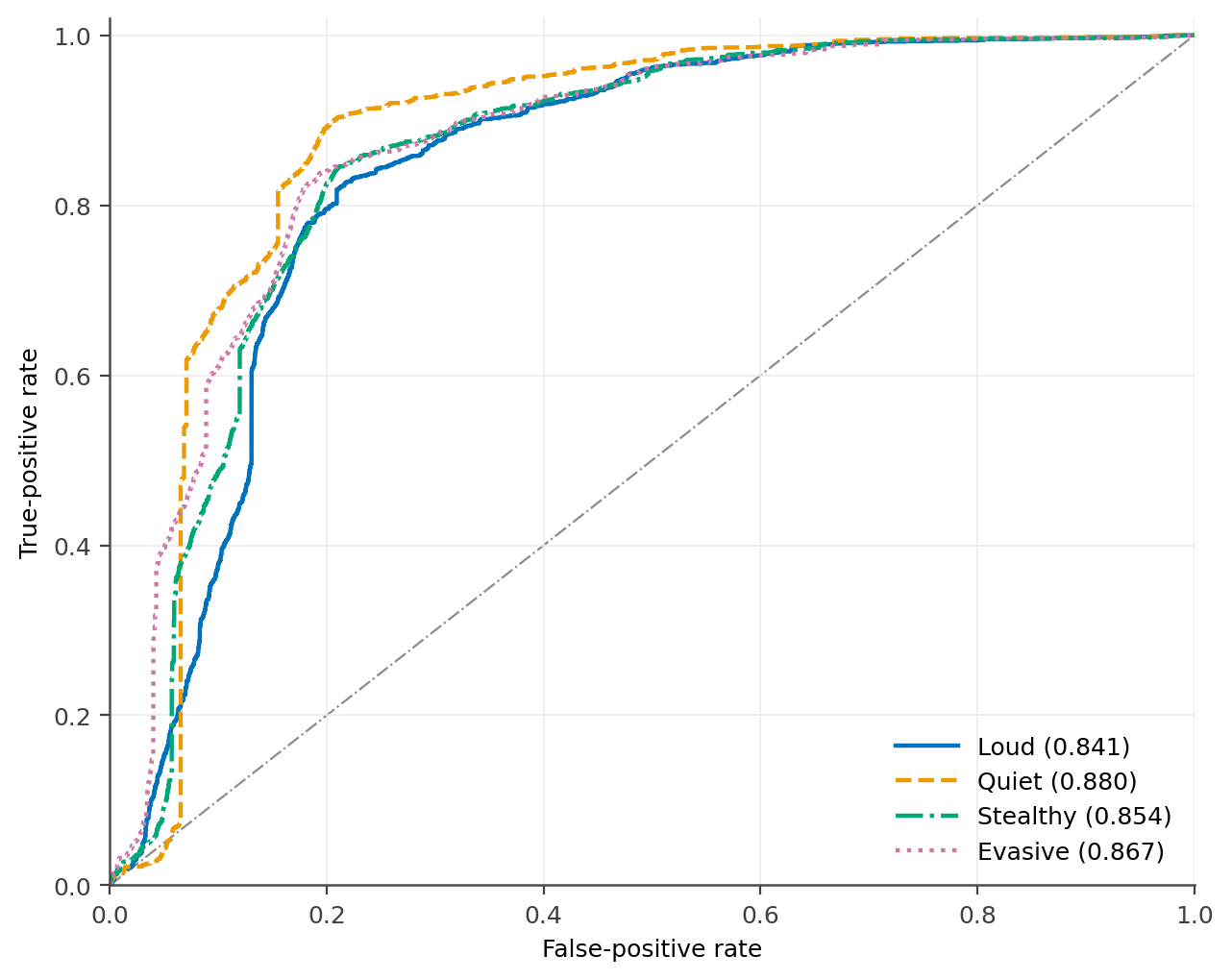}
        \caption{Velox on Windows}
        \label{fig:velox_severn_roc}
    \end{subfigure}

    \begin{subfigure}[t]{0.48\linewidth}
        \centering
        \includegraphics[width=\linewidth]{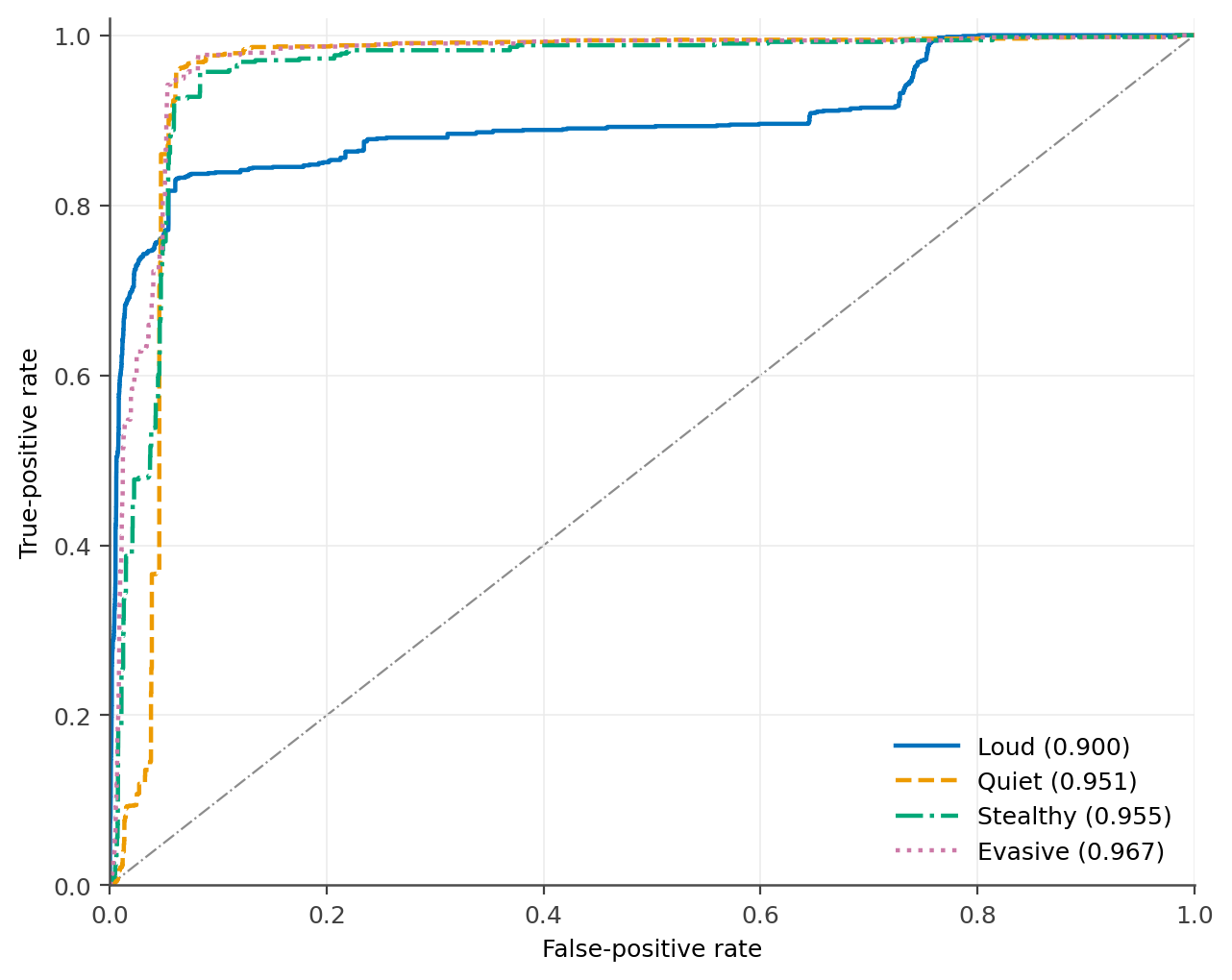}
        \caption{Orthrus on Linux}
        \label{fig:orthrus_garonne_roc}
    \end{subfigure}
    \hfill
    \begin{subfigure}[t]{0.48\linewidth}
        \centering
        \includegraphics[width=\linewidth]{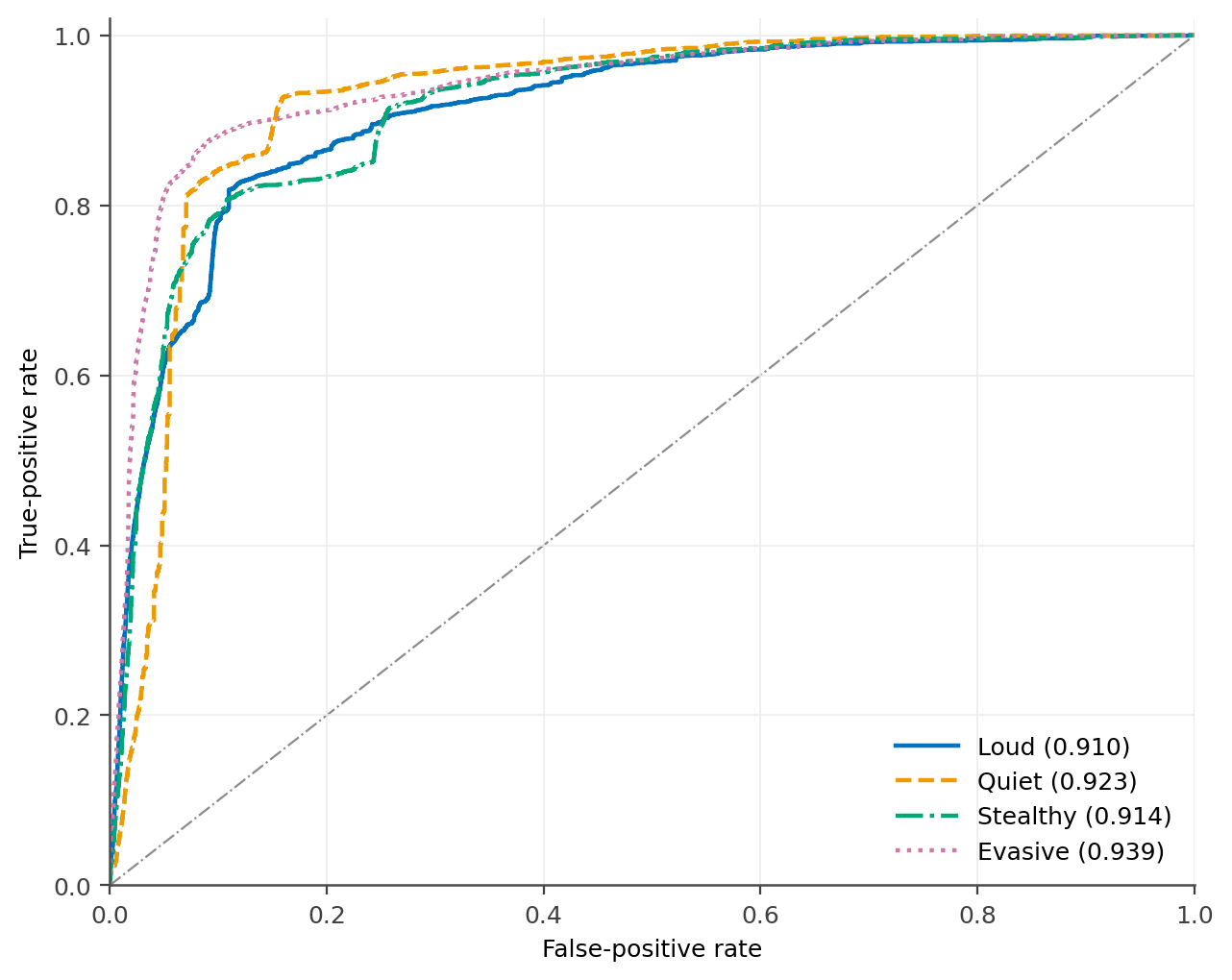}
        \caption{Orthrus on Windows}
        \label{fig:orthrus_severn_roc}
    \end{subfigure}
    
    \caption{ROC curves of FLASH~\cite{DBLP:conf/sp/RehmanAH24}, Kairos~\cite{DBLP:conf/sp/ChengLLWSPH24}, Velox~\cite{DBLP:conf/uss/BilotJLMAZP25}, and Orthrus~\cite{DBLP:conf/uss/JiangBMAZIHP25} against Linux and Windows datasets.}
    \label{fig:pids_roc}
\end{figure}

We integrate the collected data and their ground-truth labels into PIDSmaker~\cite{DBLP:conf/kdd/BilotJP26} and evaluate four SOTA detectors: FLASH~\cite{DBLP:conf/sp/RehmanAH24}, Kairos~\cite{DBLP:conf/sp/ChengLLWSPH24}, Orthrus~\cite{DBLP:conf/uss/JiangBMAZIHP25}, and Velox~\cite{DBLP:conf/uss/BilotJLMAZP25}. For each scenario, we train on the first seven days of benign captures, validate on the eighth, and test on the captures of the four attacks. We use five seeds per detector and scenario, except for Orthrus and Kairos on Windows, where their longer runtime and greater resource requirements limited us to one seed (Appendix~\ref{appendix_subsec:pids_runtime}). We consider malicious nodes as positives and benign nodes as negatives. We treat suspicious nodes as negatives: they received information from attack artifacts but did not perform attack actions themselves, since nodes that do are labeled malicious by matching or propagation. We report three metrics that allow us to compare detectors independently of how their alert thresholds are configured. ROC-AUC indicates whether malicious nodes generally receive higher scores than benign ones. PR-AUC indicates how well a detector maintains precision as it flags a larger share of the attack. When the goal is simply to establish that an attack occurred, Attack Detection Precision (ADP)~\cite{DBLP:conf/uss/BilotJLMAZP25} gives the highest precision attainable while flagging at least one malicious node. Table~\ref{table:pids_detection} reports the mean and standard deviation of these metrics, and Figure~\ref{fig:pids_roc} shows the ROC curves of the run with the highest sum of ROC-AUC values across the four attacks. The complete metrics of each individual run are available in the project online repository.

\subsubsection{Detection Outcomes} Across the four detectors and eight attacks, mean ROC-AUC is relatively high at 81\%, yet PR-AUC is low in most cases and ADP averages only 25\%. The detectors generally score malicious nodes above benign ones, but benign nodes are so numerous that even a small fraction receiving high scores can dominate the alerts. Even at the most precise thresholds that flag at least one malicious node, roughly three quarters of the flagged nodes are benign on average.
Kairos, Orthrus, and Velox account for the relatively high ROC-AUC, averaging just over 90\% across the eight attacks. For these three detectors, the main difficulty is maintaining precision as they flag more of the attack. FLASH also struggles to distinguish malicious activity from the benign workload, with mean ROC-AUC close to chance on both platforms.
Velox on Linux illustrates how a detector can provide a precise lead even when recovering more of the attack is difficult. On Loud, its ADP reaches 98\%, so an analyst can identify malicious activity with few false alarms at the most favorable threshold. Its PR-AUC on the same attack is only 2.5\%, indicating that uncovering more of that activity brings many benign nodes into the investigation. Velox achieves high mean ADP in all four Linux attacks and accounts for the higher overall ADP on Linux. Kairos and Orthrus achieve their best Linux ADP on Loud, and both average higher ADP on Windows.

\ourparagraph{Attacker restraint.} The effect of attacker restraint on ROC-AUC varies across detectors and scenarios, while PR-AUC decreases in several cases. On Linux, Kairos and Orthrus detect Loud with better precision than Quiet or Stealthy, the two attacks that use restraint techniques. Even on Loud, Kairos reaches only 35\% ADP, so roughly two thirds of its alerts are benign at the most precise threshold that exposes the attack. On Quiet and Stealthy, that benign share exceeds nine in ten for both detectors. The size of the attack may partly explain this difference. Loud involves more than ten times as many malicious processes as either restrained attacks (Table~\ref{table:scenes_statistics}), giving the detectors more opportunities to flag at least one. Velox maintains high ADP in both restrained attacks, and its PR-AUC improves on both relative to Loud.
On Windows, detectors behave differently to different attacks. Orthrus’s ADP declines from 49.89\% on Loud to 13.90\% and 7.51\%, while Kairos and Velox reach their highest ADP on Quiet, at 49.97\% and 74.04\%. The decline of Orthrus's ADP is expected, but the significant increase of Kairos and Velox is not. Velox flags the process downloading the malicious implant, while Kairos flags the implant when it touches the disk, indicating the abnormality of the technique used in this attack. 

\ourparagraph{Covert processes.} The effect of the covert processes is largely unmeasurable, because most detectors already score near zero on Stealthy: their ADP there does not exceed 7.51\%, except for Velox on Linux. Two cases are nevertheless informative. First, for Velox on Linux, ADP is unchanged at 99.9\%, but PR-AUC drops from 47.53\% to 27.21\%. We inspected the highest-ranked node and found it is a conspicuous attack node in both attacks, suggesting the attack remains at the top of the ranking, and covert processes are not successful at hiding the attack against Velox. The drop comes from the covert processes, which are labeled malicious but ranked below benign nodes: they evade detection themselves without concealing the attack. Second, for Orthrus on Windows, ADP rises from 7.51\% to 49.10\%. Its highest-ranked malicious node is a covert process, reached at about 50\% precision. A detector robust to evasiveness would rank the attack highly on both Stealthy and Evasive. Orthrus does not do that on Stealthy, so the increase reflects neither detection of the attack nor detection of the concealment.

\ourparagraph{Stability.} Kairos and Orthrus are stable across the seeds on Linux. FLASH varies most in ROC-AUC, so its ranking differs substantially between runs. Velox varies in a different way. Its ROC-AUC is stable, and its ADP on Linux’s Stealthy and Evasive attacks is nearly constant. However, its PR-AUC on Linux varies substantially on Quiet, Stealthy, and Evasive, as does its ADP on Quiet on both platforms. This variation stems from a single run on Linux and on two runs on Windows.

\begin{rqanswer}{RQ3} 
Across the eight attacks, detectors generally exhibit a high ROC-AUC, indicating good overall separation between malicious and benign nodes. Nevertheless, the precision is poor as PR-AUC ranges from near zero to roughly 50\%, and ADP averages only 25\%. For some attacks, even exposing a single malicious node leaves analysts with many false alarms to investigate. Performance also depends on the attack and the platform. Velox achieves high ADP in every Linux attack, while on Windows its ability to expose an attack varies sharply. Using \cast to compare different attacks against a common benign baseline on each platform reveals where a detector’s precision on one attack fails to carry over to another.
\end{rqanswer}

\section{Discussion}

\ourparagraph{Executed versus synthetic evasion.} Our Evasive scenes conceal the Stealthy chain by spawning benign-looking processes beneath the implant. Measured at one-hop, these processes do resemble benign activity: covertness rises from 20.5\% in Stealthy to 62.3\% in Evasive on Linux, and from 22.2\% to 40.5\% on Windows (Table~\ref{table:dataset_characterization}). Measured at two-hops, the resemblance largely disappears, falling to 20.5\% on Linux and 0.0\% on Windows. The reason is that each covert process was created by the implant, so its upstream provenance leads back to the attack regardless of how benign its own inputs appear. That lineage exists because the attack was executed. An evaluation that instead edits a provenance graph can insert benign-looking nodes without it, and so can credit an evasion technique with concealment that executing it would not provide. The same concern applies to other techniques usually evaluated by modifying telemetry, such as training-data poisoning and log tampering.

\ourparagraph{Exposing and closing detection gaps.} Evaluating several attacks against a common benign baseline exposes gaps that a single attack would hide. On Linux, Kairos and Orthrus detect the noisy Loud campaign far more precisely than the restrained attacks. 
Because the benign background is shared, these differences reflect how each detector responds to the attack rather than a change in the workload. This makes a benchmark result a starting point for improving the detector. Since each label traces back to a behavior, researchers can see which attack activity a detector misses, adjust the relevant model component, retrain on the same baseline, and re-evaluate against the same attacks to confirm the gap closes without opening another. Variants of the missed attack can be added as new scenes over the existing scenario and evaluated on already-trained models, testing whether a fix generalizes or merely fits one trace. This complements conventional ablation studies: instead of removing model components and observing the effect, researchers vary the attack activity and observe which components respond.

\ourparagraph{Labels as explicit decisions.} Some consequences of an attack are never requested by the attacker. In our Windows scenes, the Firefox exploit triggered Windows Error Reporting, which contacted Microsoft servers. We label such side effects malicious: they perform no attack actions, but they would not occur without the attack, and a detector that flags them leads an analyst to the compromise. Suspicious nodes differ in that they merely come into contact with attack artifacts during their normal activity, so we treat them as negatives. Both are conventions rather than facts. Under groundtruth reconstructed from attack reports, such conventions are applied implicitly and differ across studies. Because \cast retains the evidence behind each label, these decisions remain open: researchers can trace a side effect to the behavior that caused it, argue for a different treatment, and re-run the labeling strategy without repeating the experiment.

\section{Limitations}

\ourparagraph{Scenario development cost.} \cast automates provisioning, execution, and labeling, but an author building a scenario from scratch still invests effort in configuring the testbed, developing its benign and malicious behaviors, and identifying the indicators used for labeling. Attack-only runs and agent-supplied indicators reduce part of this work, although authors remain responsible for verifying that the resulting indicators identify the intended activity. This cost is largely front-loaded rather than recurring: once a scenario exists, its components, behaviors, and indicators are reused across subsequent experiments. It can also be shared, with dataset creators establishing the environment and initial behaviors while detection researchers reuse and extend them to investigate new conditions. Our released scenarios provide such a starting point, so that researchers need not rebuild the same experimental infrastructure.

\ourparagraph{Workload realism.} Simulating humans using agents allowed us to execute desktop activities through the same interfaces that human users operate, and the resulting workload recurs from day to day without following periodic patterns (Section~\ref{subsec:data_characterization}). However, an agent that uses a human interface is not a human user, and we make no claim that our workload reproduces an exact human behavior. We argue instead that \cast turns this gap into a design parameter. Authors control what the agent does and how often, through the task list, its weights, and the task descriptions, while the agent determines how each task is carried out and varies it between runs. The same controls can bring the workload closer to human behavior than we attempted, for instance by deriving task lists from observed user activity, following working hours, or combining several agents in different roles with scripted routines. Because the characterization measures apply equally to a generated capture and to a capture of real users, the effect of such changes can be measured rather than assumed.

\section{Related Work}
\label{sec:related_work}

\ourparagraph{Dataset generation.} Existing approaches make different trade-offs between experiment composition and labeling, as summarized in Table~\ref{tab:dataset-generation-comparison}. AutoLabel~\cite{DBLP:conf/uss/PengZLZWWZ25} provides fine-grained labeling, but requires modifications to attack tools, the operating environment, and applications with complex execution models. Adapting it to new attacks or applications can therefore require changes to the software under observation; its authors also identify GUI applications and Windows support as limitations. ConCap~\cite{DBLP:conf/satml/VerkerkenDVTA26} automates container-based experiments on Kubernetes, but labels each capture as a whole and does not run concurrent benign activity. netUnicorn~\cite{DBLP:conf/ccs/Beltiukov0GW23} separates data-collection intents from the infrastructure that executes them, but focuses on network data collection and assigns labels to entire captures rather than individual events. SOCBED~\cite{DBLP:conf/acsac/UetzHHSH21} supports reproducible experiments and controlled changes to logging, but does not provide a labeling mechanism. Kyoushi~\cite{DBLP:conf/codaspy/LandauerFSHWR22} generates testbeds and concurrent benign and malicious workloads from parameterized templates. These support variations within the supplied environment, but structural changes can require difficult coordinated modifications to infrastructure and simulation configurations. PROVATTACK~\cite{cai2026building} combines Aurora-generated attack chains~\cite{DBLP:conf/acns/WangLJWSRC26} with human and agent-generated benign activity to construct Windows provenance datasets. The authors present this as initial work and do not provide sufficient detail to determine its composability and labeling approach. unlike these systems, \cast combines composable experiments, which support controlled variation, with explicit labeling strategies that preserve the execution evidence needed to audit and refine a dataset’s labels.

\ourparagraph{Attack generation.} Automated attack-generation systems could lower the cost of creating new attack scenes in \cast by reducing the manual effort required to construct and execute attacker behavior. Integrating these systems through \cast’s behavior abstraction would allow authors to add new attacks while reusing the scenario’s environment, benign workload, and monitors.
One line of work reduces the effort of constructing executable attacks. Lore~\cite{DBLP:journals/tdsc/Holm23} selects red-team actions using Boolean rules and learned models, while ChainReactor~\cite{DBLP:conf/uss/PasqualeGIPCKV24} uses symbolic planning to construct privilege-escalation chains from vulnerabilities and benign actions. Language-model-based systems extend this automation to actions guided by observations: PentestGPT~\cite{DBLP:conf/uss/DengLVLLX0R0024} and PentestAgent~\cite{DBLP:conf/asiaccs/Shen0LCZSWR25} support penetration-testing workflows, while Incalmo~\cite{DBLP:conf/sp/SingerLAJBS26} coordinates autonomous attacks across hosts through high-level tasks and specialized agents.
For detector evaluation, attack generation also provides ways to target weaknesses in coverage and detection. Hutzelmann et al.~\cite{DBLP:journals/tdsc/HutzelmannMPP24} optimize attack samples for automotive intrusion detection evaluation, while TATA~\cite{DBLP:conf/esorics/AnserFCK25} identifies gaps in network intrusion detection test sets and generates targeted additional traffic. StealthCup~\cite{DBLP:conf/asiaccs/KernSSSLAFW26} elicits adaptive, multistage attacks from human testers through a competition that penalizes detection. Provenance mimicry attacks~\cite{DBLP:conf/ndss/GoyalH0023} and PROVNINJA~\cite{DBLP:conf/uss/MukherjeeW0WCKK23} explore evasion through benign-looking activity, with PROVNINJA translating variants derived from benign execution profiles into executable system actions. Laccolith~\cite{DBLP:journals/tdsc/OrbinatoFCN24} addresses the detectability of the emulation mechanism itself through hypervisor-assisted execution. These approaches motivate the ability to vary attacker behavior and its execution mechanism when studying detection, a form of experiment control supported by \cast.
Aurora~\cite{DBLP:conf/acns/WangLJWSRC26} connects attack generation directly to dataset construction, combining modular actions, language models, and symbolic planning to execute attack chains tailored to threat-intelligence reports and target environments. It uses the resulting dataset to evaluate intrusion detectors. \cast addresses the complementary problem of controlling the surrounding experiment; Aurora-generated chains could be supplied as behaviors within \cast scenes.

\section*{Conclusions}

We presented \cast, a framework that gives researchers control over how attack datasets are generated and labeled. Researchers can reuse and revise scenarios and behaviors, while time-bounded input/output behavior records support labeling strategies whose results can be inspected, reproduced, and revised without rerunning an experiment. We demonstrated \cast through Linux and Windows desktop scenarios, each combining a benign training baseline with four attack scenes. The resulting datasets retain recurring benign activity while exposing detectors to distinct attack footprints. Our evaluation of four recent PIDSs shows that strong overall separation between benign and malicious nodes does not necessarily yield precise detection, and that success on one attack does not guarantee comparable performance on another.

\section*{Ethical Considerations}
Our experiments reproduce real attack techniques and use working exploits. We do not introduce new vulnerabilities or previously undisclosed exploitation techniques. The exploits used in our scenarios are publicly documented and widely available through existing proof-of-concept implementations and security tooling. We adapted these exploits to our controlled experimental environments using established methods and publicly available tools. We executed all attacks exclusively against systems provisioned for our experiments, within isolated test environments under our control.

\section*{Open Science}
Once this paper has been accepted for publication, we will publicly release the CAST framework, the Linux and Windows scenario implementations, and the labeled datasets generated in this study.

\bibliography{references}

@inproceedings{DAPT2020,
title = "DAPT 2020 - Constructing a Benchmark Dataset for Advanced Persistent Threats",
author = "Sowmya Myneni and Ankur Chowdhary and Abdulhakim Sabur and Sailik Sengupta and Garima Agrawal and Dijiang Huang and Myong Kang",
year = "2020",
doi = "10.1007/978-3-030-59621-7\_8",
language = "English (US)",
isbn = "9783030596200",
pages = "138--163",
booktitle = "Deployable Machine Learning for Security Defense - 1st International Workshop, MLHat 2020, Proceedings",
address = "Germany",
}

@article{DBLP:journals/cn/MyneniJSADCH23,
  author       = {Sowmya Myneni and
                  Kritshekhar Jha and
                  Abdulhakim Sabur and
                  Garima Agrawal and
                  Yuli Deng and
                  Ankur Chowdhary and
                  Dijiang Huang},
  title        = {Unraveled - {A} semi-synthetic dataset for Advanced Persistent Threats},
  journal      = {Comput. Networks},
  volume       = {227},
  pages        = {109688},
  year         = {2023},
  url          = {https://doi.org/10.1016/j.comnet.2023.109688},
  doi          = {10.1016/J.COMNET.2023.109688},
  bibsource    = {dblp computer science bibliography, https://dblp.org}
}

@inproceedings{DBLP:conf/uss/JiangBMAZIHP25,
  author       = {Baoxiang Jiang and
                  Tristan Bilot and
                  Nour El Madhoun and
                  Khaldoun Al Agha and
                  Anis Zouaoui and
                  Shahrear Iqbal and
                  Xueyuan Han and
                  Thomas Pasquier},
  editor       = {Lujo Bauer and
                  Giancarlo Pellegrino},
  title        = {{ORTHRUS:} Achieving High Quality of Attribution in Provenance-based
                  Intrusion Detection Systems},
  booktitle    = {34th {USENIX} Security Symposium, {USENIX} Security 2025, Seattle,
                  WA, USA, August 13-15, 2025},
  pages        = {7173--7192},
  publisher    = {{USENIX} Association},
  year         = {2025},
  url          = {https://www.usenix.org/conference/usenixsecurity25/presentation/jiang-baoxiang},
  bibsource    = {dblp computer science bibliography, https://dblp.org}
}

@inproceedings{WhenWeTalkLogs,
  author       = {Jason Liu and
                  Muhammad Adil Inam and
                  Akul Goyal and
                  Andy Riddle and
                  Kim Westfall and
                  Adam Bates},
  editor       = {Marina Blanton and
                  William Enck and
                  Cristina Nita{-}Rotaru},
  title        = {What We Talk About When We Talk About Logs: Understanding the Effects
                  of Dataset Quality on Endpoint Threat Detection Research},
  booktitle    = {{IEEE} Symposium on Security and Privacy, {SP} 2025, San Francisco,
                  CA, USA, May 12-15, 2025},
  pages        = {112--129},
  publisher    = {{IEEE}},
  year         = {2025},
  url          = {https://doi.org/10.1109/SP61157.2025.00112},
  doi          = {10.1109/SP61157.2025.00112},
  bibsource    = {dblp computer science bibliography, https://dblp.org}
}

@inproceedings{DBLP:conf/uss/BilotJLMAZP25,
  author       = {Tristan Bilot and
                  Baoxiang Jiang and
                  Zefeng Li and
                  Nour El Madhoun and
                  Khaldoun Al Agha and
                  Anis Zouaoui and
                  Thomas Pasquier},
  editor       = {Lujo Bauer and
                  Giancarlo Pellegrino},
  title        = {Sometimes Simpler is Better: {A} Comprehensive Analysis of State-of-the-Art
                  Provenance-Based Intrusion Detection Systems},
  booktitle    = {34th {USENIX} Security Symposium, {USENIX} Security 2025, Seattle,
                  WA, USA, August 13-15, 2025},
  pages        = {7193--7212},
  publisher    = {{USENIX} Association},
  year         = {2025},
  url          = {https://www.usenix.org/conference/usenixsecurity25/presentation/bilot},
  bibsource    = {dblp computer science bibliography, https://dblp.org}
}

@inproceedings{DBLP:conf/uss/Fang0LAJ0YLX22,
  author       = {Pengcheng Fang and
                  Peng Gao and
                  Changlin Liu and
                  Erman Ayday and
                  Kangkook Jee and
                  Ting Wang and
                  Yanfang (Fanny) Ye and
                  Zhuotao Liu and
                  Xusheng Xiao},
  editor       = {Kevin R. B. Butler and
                  Kurt Thomas},
  title        = {Back-Propagating System Dependency Impact for Attack Investigation},
  booktitle    = {31st {USENIX} Security Symposium, {USENIX} Security 2022, Boston,
                  MA, USA, August 10-12, 2022},
  pages        = {2461--2478},
  publisher    = {{USENIX} Association},
  year         = {2022},
  url          = {https://www.usenix.org/conference/usenixsecurity22/presentation/fang},
  bibsource    = {dblp computer science bibliography, https://dblp.org}
}

@inproceedings{DBLP:conf/acsac/MichaelMLGH020,
  author       = {Noor Michael and
                  Jaron Mink and
                  Jason Liu and
                  Sneha Gaur and
                  Wajih Ul Hassan and
                  Adam Bates},
  title        = {On the Forensic Validity of Approximated Audit Logs},
  booktitle    = {{ACSAC} '20: Annual Computer Security Applications Conference, Virtual
                  Event / Austin, TX, USA, 7-11 December, 2020},
  pages        = {189--202},
  publisher    = {{ACM}},
  year         = {2020},
  url          = {https://doi.org/10.1145/3427228.3427272},
  doi          = {10.1145/3427228.3427272},
  bibsource    = {dblp computer science bibliography, https://dblp.org}
}

@inproceedings{DBLP:conf/kdd/BilotJP26,
  author       = {Tristan Bilot and
                  Baoxiang Jiang and
                  Thomas Pasquier},
  editor       = {Won Kim and
                  Jae{-}Gil Lee and
                  Kyuseok Shim and
                  James Caverlee and
                  David F. Gleich and
                  Xiangliang Zhang and
                  Qi He and
                  Faisal Farooq and
                  R{\'{o}}mer Rosales and
                  Sayan Ranu and
                  Haixun Wang and
                  Yan Liu and
                  Carl Yang and
                  Leman Akoglu and
                  Nitesh V. Chawla and
                  Vagelis Papalexakis},
  title        = {PIDSMaker: Building and Evaluating Provenance-based Intrusion Detection
                  Systems},
  booktitle    = {Proceedings of the 32nd {ACM} {SIGKDD} Conference on Knowledge Discovery
                  and Data Mining V.2, {KDD} 2026, Jeju Island, Korea, August 9-13,
                  2026},
  pages        = {8659--8670},
  publisher    = {{ACM}},
  year         = {2026},
  url          = {https://doi.org/10.1145/3770855.3817514},
  doi          = {10.1145/3770855.3817514},
  bibsource    = {dblp computer science bibliography, https://dblp.org}
}

@inproceedings{DBLP:conf/sp/RehmanAH24,
  author       = {Mati Ur Rehman and
                  Hadi Ahmadi and
                  Wajih Ul Hassan},
  title        = {Flash: {A} Comprehensive Approach to Intrusion Detection via Provenance
                  Graph Representation Learning},
  booktitle    = {{IEEE} Symposium on Security and Privacy, {SP} 2024, San Francisco,
                  CA, USA, May 19-23, 2024},
  pages        = {3552--3570},
  publisher    = {{IEEE}},
  year         = {2024},
  url          = {https://doi.org/10.1109/SP54263.2024.00139},
  doi          = {10.1109/SP54263.2024.00139},
  bibsource    = {dblp computer science bibliography, https://dblp.org}
}

@article{DBLP:journals/tifs/WangWZSYHZSY22,
  author       = {Su Wang and
                  Zhiliang Wang and
                  Tao Zhou and
                  Hongbin Sun and
                  Xia Yin and
                  Dongqi Han and
                  Han Zhang and
                  Xingang Shi and
                  Jiahai Yang},
  title        = {{THREATRACE:} Detecting and Tracing Host-Based Threats in Node Level
                  Through Provenance Graph Learning},
  journal      = {{IEEE} Trans. Inf. Forensics Secur.},
  volume       = {17},
  pages        = {3972--3987},
  year         = {2022},
  url          = {https://doi.org/10.1109/TIFS.2022.3208815},
  doi          = {10.1109/TIFS.2022.3208815},
  bibsource    = {dblp computer science bibliography, https://dblp.org}
}

@inproceedings{DBLP:conf/sp/ChengLLWSPH24,
  author       = {Zijun Cheng and
                  Qiujian Lv and
                  Jinyuan Liang and
                  Yan Wang and
                  Degang Sun and
                  Thomas Pasquier and
                  Xueyuan Han},
  title        = {Kairos: Practical Intrusion Detection and Investigation using Whole-system
                  Provenance},
  booktitle    = {{IEEE} Symposium on Security and Privacy, {SP} 2024, San Francisco,
                  CA, USA, May 19-23, 2024},
  pages        = {3533--3551},
  publisher    = {{IEEE}},
  year         = {2024},
  url          = {https://doi.org/10.1109/SP54263.2024.00005},
  doi          = {10.1109/SP54263.2024.00005},
  bibsource    = {dblp computer science bibliography, https://dblp.org}
}

@inproceedings{DBLP:conf/sp/InamCGLMMGBH23,
  author       = {Muhammad Adil Inam and
                  Yinfang Chen and
                  Akul Goyal and
                  Jason Liu and
                  Jaron Mink and
                  Noor Michael and
                  Sneha Gaur and
                  Adam Bates and
                  Wajih Ul Hassan},
  title        = {SoK: History is a Vast Early Warning System: Auditing the Provenance
                  of System Intrusions},
  booktitle    = {44th {IEEE} Symposium on Security and Privacy, {SP} 2023, San Francisco,
                  CA, USA, May 21-25, 2023},
  pages        = {2620--2638},
  publisher    = {{IEEE}},
  year         = {2023},
  url          = {https://doi.org/10.1109/SP46215.2023.10179405},
  doi          = {10.1109/SP46215.2023.10179405},
  bibsource    = {dblp computer science bibliography, https://dblp.org}
}

@inproceedings{DBLP:conf/icissp/SharafaldinLG18,
  author       = {Iman Sharafaldin and
                  Arash Habibi Lashkari and
                  Ali A. Ghorbani},
  editor       = {Paolo Mori and
                  Steven Furnell and
                  Olivier Camp},
  title        = {Toward Generating a New Intrusion Detection Dataset and Intrusion
                  Traffic Characterization},
  booktitle    = {Proceedings of the 4th International Conference on Information Systems
                  Security and Privacy, {ICISSP} 2018, Funchal, Madeira - Portugal,
                  January 22-24, 2018},
  pages        = {108--116},
  publisher    = {SciTePress},
  year         = {2018},
  url          = {https://doi.org/10.5220/0006639801080116},
  doi          = {10.5220/0006639801080116},
  bibsource    = {dblp computer science bibliography, https://dblp.org}
}

@inproceedings{DBLP:conf/uss/ArpQPWPWCR22,
  author       = {Daniel Arp and
                  Erwin Quiring and
                  Feargus Pendlebury and
                  Alexander Warnecke and
                  Fabio Pierazzi and
                  Christian Wressnegger and
                  Lorenzo Cavallaro and
                  Konrad Rieck},
  editor       = {Kevin R. B. Butler and
                  Kurt Thomas},
  title        = {Dos and Don'ts of Machine Learning in Computer Security},
  booktitle    = {31st {USENIX} Security Symposium, {USENIX} Security 2022, Boston,
                  MA, USA, August 10-12, 2022},
  pages        = {3971--3988},
  publisher    = {{USENIX} Association},
  year         = {2022},
  url          = {https://www.usenix.org/conference/usenixsecurity22/presentation/arp},
  bibsource    = {dblp computer science bibliography, https://dblp.org}
}

@inproceedings{DBLP:conf/uss/JiaXN0ZW24,
  author       = {Zian Jia and
                  Yun Xiong and
                  Yuhong Nan and
                  Yao Zhang and
                  Jinjing Zhao and
                  Mi Wen},
  editor       = {Davide Balzarotti and
                  Wenyuan Xu},
  title        = {{MAGIC:} Detecting Advanced Persistent Threats via Masked Graph Representation
                  Learning},
  booktitle    = {33rd {USENIX} Security Symposium, {USENIX} Security 2024, Philadelphia,
                  PA, USA, August 14-16, 2024},
  publisher    = {{USENIX} Association},
  year         = {2024},
  url          = {https://www.usenix.org/conference/usenixsecurity24/presentation/jia-zian},
  bibsource    = {dblp computer science bibliography, https://dblp.org}
}

@inproceedings{DBLP:conf/uss/PengZLZWWZ25,
  author       = {Yihao Peng and
                  Tongxin Zhang and
                  Jieshao Lai and
                  Yuxuan Zhang and
                  Yiming Wu and
                  Hai Wan and
                  Xibin Zhao},
  editor       = {Lujo Bauer and
                  Giancarlo Pellegrino},
  title        = {AutoLabel: Automated Fine-Grained Log Labeling for Cyber Attack Dataset
                  Generation},
  booktitle    = {34th {USENIX} Security Symposium, {USENIX} Security 2025, Seattle,
                  WA, USA, August 13-15, 2025},
  pages        = {547--566},
  publisher    = {{USENIX} Association},
  year         = {2025},
  url          = {https://www.usenix.org/conference/usenixsecurity25/presentation/peng-yihao},
  bibsource    = {dblp computer science bibliography, https://dblp.org}
}

@inproceedings{DBLP:conf/satml/VerkerkenDVTA26,
  author       = {Miel Verkerken and
                  Laurens D'hooge and
                  Bruno Volckaert and
                  Filip De Turck and
                  Giovanni Apruzzese},
  title        = {ConCap: Practical Network Traffic Generation for (ML-and) Flow-based
                  Intrusion Detection Systems},
  booktitle    = {{IEEE} Conference on Secure and Trustworthy Machine Learning, SaTML
                  2026, Munich, Germany, March 23-25, 2026},
  pages        = {806--828},
  publisher    = {{IEEE}},
  year         = {2026},
  url          = {https://doi.org/10.1109/SaTML68715.2026.00051},
  doi          = {10.1109/SATML68715.2026.00051},
  bibsource    = {dblp computer science bibliography, https://dblp.org}
}

@inproceedings{DBLP:conf/codaspy/LandauerFSHWR22,
  author       = {Max Landauer and
                  Maximilian Frank and
                  Florian Skopik and
                  Wolfgang Hotwagner and
                  Markus Wurzenberger and
                  Andreas Rauber},
  editor       = {Maanak Gupta and
                  Sajad Khorsandroo and
                  Mahmoud Abdelsalam},
  title        = {A Framework for Automatic Labeling of Log Datasets from Model-driven
                  Testbeds for {HIDS} Evaluation},
  booktitle    = {Sat-CPS@CODASPY 2022: Proceedings of the 2022 {ACM} Workshop on Secure
                  and Trustworthy Cyber-Physical Systems, Baltimore, MD, USA, 27 April
                  2022},
  pages        = {77--86},
  publisher    = {{ACM}},
  year         = {2022},
  url          = {https://doi.org/10.1145/3510547.3517924},
  doi          = {10.1145/3510547.3517924},
  bibsource    = {dblp computer science bibliography, https://dblp.org}
}

@article{DBLP:journals/corr/abs-2608-01454,
  author       = {Lorenzo Guerra and
                  Thomas Chapuis and
                  Guillaume Duc and
                  Pavlo Mozharovskyi and
                  Van{-}Tam Nguyen},
  title        = {How Benchmarks and Evaluation Protocols Shape Conclusions in Provenance-Based
                  Intrusion Detection},
  journal      = {CoRR},
  volume       = {abs/2608.01454},
  year         = {2026},
  url          = {https://doi.org/10.48550/arXiv.2608.01454},
  doi          = {10.48550/ARXIV.2608.01454},
  eprinttype   = {arXiv},
  eprint       = {2608.01454},
  bibsource    = {dblp computer science bibliography, https://dblp.org}
}

@misc{DarpaTC,
  author       = {{DARPA}},
  title        = {Transparent Computing Engagement 3 and 5 Data Release},
  howpublished = {\url{https://github.com/darpa-i2o/Transparent-Computing}},
  year         = {2020},
  note         = {Accessed: 2026-08-17}
}

@misc{DarpaOpTC,
  author       = {{DARPA}},
  title        = {Operationally Transparent Cyber (OpTC) Data Release},
  howpublished = {\url{https://github.com/FiveDirections/OpTC-data}},
  year         = {2020},
  note         = {Accessed: 2026-08-17}
}

@inproceedings{cai2026building,
  title={Building next-generation datasets for provenance-based intrusion detection},
  author={Cai, Qizhi and Wang, Lingzhi and Zhu, Yao and Chen, Zhipeng and Shen, Xiangmin and Li, Zhenyuan},
  booktitle={Workshop on Predictive and Robust Intrusion System Modeling (PRISM), co-located with NDSS. https://www. ndsssymposium. org/ndss2026/co-located-events/prism},
  year={2026}
}

@inproceedings{DBLP:conf/ndss/GoyalH0023,
  author       = {Akul Goyal and
                  Xueyuan Han and
                  Gang Wang and
                  Adam Bates},
  title        = {Sometimes, You Aren't What You Do: Mimicry Attacks against Provenance
                  Graph Host Intrusion Detection Systems},
  booktitle    = {30th Annual Network and Distributed System Security Symposium, {NDSS}
                  2023, San Diego, California, USA, February 27 - March 3, 2023},
  publisher    = {The Internet Society},
  year         = {2023},
  url          = {https://www.ndss-symposium.org/ndss-paper/sometimes-you-arent-what-you-do-mimicry-attacks-against-provenance-graph-host-intrusion-detection-systems/},
  bibsource    = {dblp computer science bibliography, https://dblp.org}
}

@inproceedings{DBLP:conf/acsac/UetzHHSH21,
  author       = {Rafael Uetz and
                  Christian Hemminghaus and
                  Louis Hackl{\"{a}}nder and
                  Philipp Schlipper and
                  Martin Henze},
  title        = {Reproducible and Adaptable Log Data Generation for Sound Cybersecurity
                  Experiments},
  booktitle    = {{ACSAC} '21: Annual Computer Security Applications Conference, Virtual
                  Event, USA, December 6 - 10, 2021},
  pages        = {690--705},
  publisher    = {{ACM}},
  year         = {2021},
  url          = {https://doi.org/10.1145/3485832.3488020},
  doi          = {10.1145/3485832.3488020},
  bibsource    = {dblp computer science bibliography, https://dblp.org}
}

@article{DBLP:journals/tr/LandauerSWHR21,
  author       = {Max Landauer and
                  Florian Skopik and
                  Markus Wurzenberger and
                  Wolfgang Hotwagner and
                  Andreas Rauber},
  title        = {Have it Your Way: Generating Customized Log Datasets With a Model-Driven
                  Simulation Testbed},
  journal      = {{IEEE} Trans. Reliab.},
  volume       = {70},
  number       = {1},
  pages        = {402--415},
  year         = {2021},
  url          = {https://doi.org/10.1109/TR.2020.3031317},
  doi          = {10.1109/TR.2020.3031317},
  bibsource    = {dblp computer science bibliography, https://dblp.org}
}

@misc{etw,
  author       = {{Microsoft}},
  title        = {Event Tracing},
  howpublished = {\url{https://learn.microsoft.com/en-us/windows/win32/etw/event-tracing-portal}},
  note         = {Accessed: 2026-09-18}
}

@misc{sysdig,
  author       = {{Sysdig}},
  title        = {Sysdig},
  howpublished = {\url{https://github.com/draios/sysdig}},
  note         = {Accessed: 2026-09-18}
}

@inproceedings{DBLP:conf/ccs/Beltiukov0GW23,
  author       = {Roman Beltiukov and
                  Wenbo Guo and
                  Arpit Gupta and
                  Walter Willinger},
  editor       = {Weizhi Meng and
                  Christian Damsgaard Jensen and
                  Cas Cremers and
                  Engin Kirda},
  title        = {In Search of netUnicorn: {A} Data-Collection Platform to Develop Generalizable
                  {ML} Models for Network Security Problems},
  booktitle    = {Proceedings of the 2023 {ACM} {SIGSAC} Conference on Computer and
                  Communications Security, {CCS} 2023, Copenhagen, Denmark, November
                  26-30, 2023},
  pages        = {2217--2231},
  publisher    = {{ACM}},
  year         = {2023},
  url          = {https://doi.org/10.1145/3576915.3623075},
  doi          = {10.1145/3576915.3623075},
  bibsource    = {dblp computer science bibliography, https://dblp.org}
}

@techreport{strom2018mitre,
  title       = {{MITRE ATT\&CK}: Design and Philosophy},
  author      = {Strom, Blake E. and Applebaum, Andy and Miller, Doug P. and Nickels, Kathryn C. and Pennington, Adam G. and Thomas, Cody B.},
  institution = {The MITRE Corporation},
  number      = {MP180360R1},
  year        = {2020},
  month       = mar,
  note        = {\url{https://attack.mitre.org/docs/ATTACK_Design_and_Philosophy_March_2020.pdf}}
}

@inproceedings{DBLP:conf/acsac/AldaihanAM25,
  author       = {Abdullah Aldaihan and
                  Fahad Alotaibi and
                  Sergio Maffeis},
  title        = {Clouseau: {A} Hierarchical Multi-Agent Approach for Autonomous Attack
                  Investigation},
  booktitle    = {{IEEE} Annual Computer Security Applications Conference, {ACSAC} 2025,
                  Honolulu, HI, USA, December 8-12, 2025},
  pages        = {516--532},
  publisher    = {{IEEE}},
  year         = {2025},
  url          = {https://doi.org/10.1109/ACSAC67867.2025.00051},
  doi          = {10.1109/ACSAC67867.2025.00051},
  bibsource    = {dblp computer science bibliography, https://dblp.org}
}

@article{DBLP:journals/tdsc/Holm23,
  author       = {Hannes Holm},
  title        = {Lore a Red Team Emulation Tool},
  journal      = {{IEEE} Trans. Dependable Secur. Comput.},
  volume       = {20},
  number       = {2},
  pages        = {1596--1608},
  year         = {2023},
  url          = {https://doi.org/10.1109/TDSC.2022.3160792},
  doi          = {10.1109/TDSC.2022.3160792},
  bibsource    = {dblp computer science bibliography, https://dblp.org}
}

@inproceedings{DBLP:conf/uss/PasqualeGIPCKV24,
  author       = {Giulio De Pasquale and
                  Ilya Grishchenko and
                  Riccardo Iesari and
                  Gabriel Pizarro and
                  Lorenzo Cavallaro and
                  Christopher Kruegel and
                  Giovanni Vigna},
  editor       = {Davide Balzarotti and
                  Wenyuan Xu},
  title        = {ChainReactor: Automated Privilege Escalation Chain Discovery via {AI}
                  Planning},
  booktitle    = {33rd {USENIX} Security Symposium, {USENIX} Security 2024, Philadelphia,
                  PA, USA, August 14-16, 2024},
  publisher    = {{USENIX} Association},
  year         = {2024},
  url          = {https://www.usenix.org/conference/usenixsecurity24/presentation/de-pasqual},
  bibsource    = {dblp computer science bibliography, https://dblp.org}
}

@inproceedings{DBLP:conf/uss/DengLVLLX0R0024,
  author       = {Gelei Deng and
                  Yi Liu and
                  V{\'{\i}}ctor Mayoral Vilches and
                  Peng Liu and
                  Yuekang Li and
                  Yuan Xu and
                  Martin Pinzger and
                  Stefan Rass and
                  Tianwei Zhang and
                  Yang Liu},
  editor       = {Davide Balzarotti and
                  Wenyuan Xu},
  title        = {PentestGPT: Evaluating and Harnessing Large Language Models for Automated
                  Penetration Testing},
  booktitle    = {33rd {USENIX} Security Symposium, {USENIX} Security 2024, Philadelphia,
                  PA, USA, August 14-16, 2024},
  publisher    = {{USENIX} Association},
  year         = {2024},
  url          = {https://www.usenix.org/conference/usenixsecurity24/presentation/deng},
  bibsource    = {dblp computer science bibliography, https://dblp.org}
}

@inproceedings{DBLP:conf/asiaccs/Shen0LCZSWR25,
  author       = {Xiangmin Shen and
                  Lingzhi Wang and
                  Zhenyuan Li and
                  Yan Chen and
                  Wencheng Zhao and
                  Dawei Sun and
                  Jiashui Wang and
                  Wei Ruan},
  title        = {PentestAgent: Incorporating {LLM} Agents to Automated Penetration
                  Testing},
  booktitle    = {Proceedings of the 20th {ACM} Asia Conference on Computer and Communications
                  Security, {ASIA} {CCS} 2025, Hanoi, Vietnam, August 25-29, 2025},
  pages        = {375--391},
  publisher    = {{ACM}},
  year         = {2025},
  url          = {https://doi.org/10.1145/3708821.3733882},
  doi          = {10.1145/3708821.3733882},
  bibsource    = {dblp computer science bibliography, https://dblp.org}
}

@inproceedings{DBLP:conf/sp/SingerLAJBS26,
  author       = {Brian Singer and
                  Keane Lucas and
                  Lakshmi Adiga and
                  Meghna Jain and
                  Lujo Bauer and
                  Vyas Sekar},
  title        = {Incalmo: an Autonomous Llm-Assisted System for Red Teaming Multi-Host
                  Networks},
  booktitle    = {{IEEE} Symposium on Security and Privacy, {SP} 2026, San Francisco,
                  CA, USA, May 18-21, 2026},
  pages        = {4282--4300},
  publisher    = {{IEEE}},
  year         = {2026},
  url          = {https://doi.org/10.1109/SP63933.2026.00132},
  doi          = {10.1109/SP63933.2026.00132},
  bibsource    = {dblp computer science bibliography, https://dblp.org}
}

@inproceedings{DBLP:conf/uss/MukherjeeW0WCKK23,
  author       = {Kunal Mukherjee and
                  Joshua Wiedemeier and
                  Tianhao Wang and
                  James Wei and
                  Feng Chen and
                  Muhyun Kim and
                  Murat Kantarcioglu and
                  Kangkook Jee},
  editor       = {Joseph A. Calandrino and
                  Carmela Troncoso},
  title        = {Evading Provenance-Based {ML} Detectors with Adversarial System Actions},
  booktitle    = {32nd {USENIX} Security Symposium, {USENIX} Security 2023, Anaheim,
                  CA, USA, August 9-11, 2023},
  pages        = {1199--1216},
  publisher    = {{USENIX} Association},
  year         = {2023},
  url          = {https://www.usenix.org/conference/usenixsecurity23/presentation/mukherjee},
  bibsource    = {dblp computer science bibliography, https://dblp.org}
}

@article{DBLP:journals/tdsc/OrbinatoFCN24,
  author       = {Vittorio Orbinato and
                  Marco Carlo Feliciano and
                  Domenico Cotroneo and
                  Roberto Natella},
  title        = {Laccolith: Hypervisor-Based Adversary Emulation With Anti-Detection},
  journal      = {{IEEE} Trans. Dependable Secur. Comput.},
  volume       = {21},
  number       = {6},
  pages        = {5374--5387},
  year         = {2024},
  url          = {https://doi.org/10.1109/TDSC.2024.3376129},
  doi          = {10.1109/TDSC.2024.3376129},
  bibsource    = {dblp computer science bibliography, https://dblp.org}
}

@inproceedings{DBLP:conf/asiaccs/KernSSSLAFW26,
  author       = {Manuel Kern and
                  Dominik Steffan and
                  Felix Schuster and
                  Florian Skopik and
                  Max Landauer and
                  David Allison and
                  Simon Freudenthaler and
                  Edgar R. Weippl},
  editor       = {Manindra Agrawal and
                  Ian Molloy and
                  Vinayaka Pandit and
                  Debdeep Mukhopadhyay and
                  Kenny Paterson},
  title        = {StealthCup: Realistic, Multi-Stage, Evasion-Focused {CTF} for Benchmarking
                  {IDS}},
  booktitle    = {Proceedings of the {ACM} Asia Conference on Computer and Communications
                  Security, {ASIA} {CCS} 2026, Bangalore, India, June 1-5, 2026},
  pages        = {1060--1073},
  publisher    = {{ACM}},
  year         = {2026},
  url          = {https://doi.org/10.1145/3779208.3806088},
  doi          = {10.1145/3779208.3806088},
  bibsource    = {dblp computer science bibliography, https://dblp.org}
}

@article{DBLP:journals/tdsc/HutzelmannMPP24,
  author       = {Thomas Hutzelmann and
                  Dominik Mauksch and
                  Ana Petrovska and
                  Alexander Pretschner},
  title        = {Generation of Tailored and Confined Datasets for {IDS} Evaluation
                  in Cyber-Physical Systems},
  journal      = {{IEEE} Trans. Dependable Secur. Comput.},
  volume       = {21},
  number       = {4},
  pages        = {3948--3962},
  year         = {2024},
  url          = {https://doi.org/10.1109/TDSC.2023.3341211},
  doi          = {10.1109/TDSC.2023.3341211},
  bibsource    = {dblp computer science bibliography, https://dblp.org}
}

@inproceedings{DBLP:conf/acns/WangLJWSRC26,
  author       = {Lingzhi Wang and
                  Zhenyuan Li and
                  Yi Jiang and
                  Zhengkai Wang and
                  Xiangmin Shen and
                  Wei Ruan and
                  Yan Chen},
  editor       = {Kangkook Jee and
                  Aniket Kate},
  title        = {From Sands to Mansions: Actionable, Customizable and Causality-Preserving
                  Cyberattack Emulation with LLM-Powered Symbolic Planning},
  booktitle    = {Applied Cryptography and Network Security - 24th International Conference,
                  {ACNS} 2026, Stony Brook, NY, USA, June 22-25, 2026, Proceedings,
                  Part {III}},
  series       = {Lecture Notes in Computer Science},
  volume       = {16573},
  pages        = {65--95},
  publisher    = {Springer},
  year         = {2026},
  url          = {https://doi.org/10.1007/978-3-032-32578-5\_3},
  doi          = {10.1007/978-3-032-32578-5\_3},
  bibsource    = {dblp computer science bibliography, https://dblp.org}
}

@inproceedings{DBLP:conf/eurosp/FloodEAD24,
  author       = {Robert Flood and
                  Gints Engelen and
                  David Aspinall and
                  Lieven Desmet},
  title        = {Bad Design Smells in Benchmark {NIDS} Datasets},
  booktitle    = {9th {IEEE} European Symposium on Security and Privacy, EuroS{\&}P
                  2024, Vienna, Austria, July 8-12, 2024},
  pages        = {658--675},
  publisher    = {{IEEE}},
  year         = {2024},
  url          = {https://doi.org/10.1109/EuroSP60621.2024.00042},
  doi          = {10.1109/EUROSP60621.2024.00042},
  bibsource    = {dblp computer science bibliography, https://dblp.org}
}

@inproceedings{DBLP:conf/uss/Thirumuruganathan24,
  author       = {Saravanan Thirumuruganathan and
                  Fatih Deniz and
                  Issa Khalil and
                  Ting Yu and
                  Mohamed Nabeel and
                  Mourad Ouzzani},
  editor       = {Davide Balzarotti and
                  Wenyuan Xu},
  title        = {Detecting and Mitigating Sampling Bias in Cybersecurity with Unlabeled
                  Data},
  booktitle    = {33rd {USENIX} Security Symposium, {USENIX} Security 2024, Philadelphia,
                  PA, USA, August 14-16, 2024},
  publisher    = {{USENIX} Association},
  year         = {2024},
  url          = {https://www.usenix.org/conference/usenixsecurity24/presentation/thirumuruganathan},
  bibsource    = {dblp computer science bibliography, https://dblp.org}
}

@inproceedings{DBLP:conf/iclr/YaoZYDSN023,
  author       = {Shunyu Yao and
                  Jeffrey Zhao and
                  Dian Yu and
                  Nan Du and
                  Izhak Shafran and
                  Karthik R. Narasimhan and
                  Yuan Cao},
  title        = {ReAct: Synergizing Reasoning and Acting in Language Models},
  booktitle    = {The Eleventh International Conference on Learning Representations,
                  {ICLR} 2023, Kigali, Rwanda, May 1-5, 2023},
  publisher    = {OpenReview.net},
  year         = {2023},
  url          = {https://openreview.net/forum?id=WE\_vluYUL-X},
  bibsource    = {dblp computer science bibliography, https://dblp.org}
}

@inproceedings{DBLP:conf/nips/XieZCLZCHCSLLXZ24,
  author       = {Tianbao Xie and
                  Danyang Zhang and
                  Jixuan Chen and
                  Xiaochuan Li and
                  Siheng Zhao and
                  Ruisheng Cao and
                  Toh Jing Hua and
                  Zhoujun Cheng and
                  Dongchan Shin and
                  Fangyu Lei and
                  Yitao Liu and
                  Yiheng Xu and
                  Shuyan Zhou and
                  Silvio Savarese and
                  Caiming Xiong and
                  Victor Zhong and
                  Tao Yu},
  editor       = {Amir Globersons and
                  Lester Mackey and
                  Danielle Belgrave and
                  Angela Fan and
                  Ulrich Paquet and
                  Jakub M. Tomczak and
                  Cheng Zhang},
  title        = {OSWorld: Benchmarking Multimodal Agents for Open-Ended Tasks in Real
                  Computer Environments},
  booktitle    = {Advances in Neural Information Processing Systems 37: Annual Conference
                  on Neural Information Processing Systems 2024, NeurIPS 2024, Vancouver,
                  BC, Canada, December 10 - 15, 2024},
  year         = {2024},
  url          = {http://papers.nips.cc/paper\_files/paper/2024/hash/5d413e48f84dc61244b6be550f1cd8f5-Abstract-Datasets\_and\_Benchmarks\_Track.html},
  bibsource    = {dblp computer science bibliography, https://dblp.org}
}

@inproceedings{DBLP:conf/sp/SekarKA24,
  author       = {R. Sekar and
                  Hanke Kimm and
                  Rohit Aich},
  title        = {eAudit: {A} Fast, Scalable and Deployable Audit Data Collection System},
  booktitle    = {{IEEE} Symposium on Security and Privacy, {SP} 2024, San Francisco,
                  CA, USA, May 19-23, 2024},
  pages        = {3571--3589},
  publisher    = {{IEEE}},
  year         = {2024},
  url          = {https://doi.org/10.1109/SP54263.2024.00087},
  doi          = {10.1109/SP54263.2024.00087},
  bibsource    = {dblp computer science bibliography, https://dblp.org}
}

@inproceedings{DBLP:conf/icml/BonattiZBDALLWK25,
  author       = {Rogerio Bonatti and
                  Dan Zhao and
                  Francesco Bonacci and
                  Dillon Dupont and
                  Sara Abdali and
                  Yinheng Li and
                  Yadong Lu and
                  Justin Wagle and
                  Kazuhito Koishida and
                  Arthur Bucker and
                  Lawrence Keunho Jang and
                  Zheng Hui},
  editor       = {Aarti Singh and
                  Maryam Fazel and
                  Daniel Hsu and
                  Simon Lacoste{-}Julien and
                  Felix Berkenkamp and
                  Tegan Maharaj and
                  Kiri Wagstaff and
                  Jerry Zhu},
  title        = {Windows Agent Arena: Evaluating Multi-Modal {OS} Agents at Scale},
  booktitle    = {Forty-second International Conference on Machine Learning, {ICML}
                  2025, Vancouver, BC, Canada, July 13-19, 2025},
  series       = {Proceedings of Machine Learning Research},
  volume       = {267},
  publisher    = {{PMLR} / OpenReview.net},
  year         = {2025},
  url          = {https://proceedings.mlr.press/v267/bonatti25a.html},
  bibsource    = {dblp computer science bibliography, https://dblp.org}
}

@article{DBLP:journals/corr/abs-2606-29537,
  author       = {Mengqi Yuan and
                  Zilong Zhou and
                  Xinzhuang Xiong and
                  Weiming Wu and
                  Jiayang Sun and
                  Jiamin Song and
                  Kaiqian Cui and
                  Bowen Wang and
                  Haoyuan Wu and
                  Yitong Li and
                  Dunjie Lu and
                  Haikong Lu and
                  Qi Zhen and
                  Xinyuan Wang and
                  Jiaqi Deng and
                  Yuhao Yang and
                  Cheng Chen and
                  Boyuan Zheng and
                  Alex Su and
                  Xiao Yu and
                  Hao Zou and
                  Saaket Agashe and
                  Xing Han L{\`{u}} and
                  Manpreet Kaur and
                  Zhengyang Qi and
                  Vincent Sunn Chen and
                  Frederic Sala and
                  Dayiheng Liu and
                  Junyang Lin and
                  Zhou Yu and
                  Yu Su and
                  Siva Reddy and
                  Xin Eric Wang and
                  Peng Qi and
                  Tianbao Xie and
                  Tao Yu},
  title        = {OSWorld2.0: Benchmarking Computer Use Agents on Long-Horizon Real-World
                  Tasks},
  journal      = {CoRR},
  volume       = {abs/2606.29537},
  year         = {2026},
  url          = {https://doi.org/10.48550/arXiv.2606.29537},
  doi          = {10.48550/ARXIV.2606.29537},
  eprinttype   = {arXiv},
  eprint       = {2606.29537},
  bibsource    = {dblp computer science bibliography, https://dblp.org}
}

@inproceedings{DBLP:conf/esorics/AnserFCK25,
  author       = {Omar Anser and
                  J{\'{e}}r{\^{o}}me Fran{\c{c}}ois and
                  Isabelle Chrisment and
                  Daishi Kondo},
  editor       = {Vincent Nicomette and
                  Abdelmalek Benzekri and
                  Nora Boulahia{-}Cuppens and
                  Jaideep Vaidya},
  title        = {{TATA:} Benchmark {NIDS} Test Sets Assessment and Targeted Augmentation},
  booktitle    = {Computer Security - {ESORICS} 2025 - 30th European Symposium on Research
                  in Computer Security, Toulouse, France, September 22-24, 2025, Proceedings,
                  Part {I}},
  series       = {Lecture Notes in Computer Science},
  volume       = {16053},
  pages        = {21--41},
  publisher    = {Springer},
  year         = {2025},
  url          = {https://doi.org/10.1007/978-3-032-07884-1\_2},
  doi          = {10.1007/978-3-032-07884-1\_2},
  bibsource    = {dblp computer science bibliography, https://dblp.org}
}

@misc{proofpoint2026fakeupdates,
  author = {{Proofpoint Threat Research Team}},
  title = {Sayonara, {SocGholish}: Operation Endgame Disrupts Major Cybercrime Operation},
  year = {2026},
  month = jun,
  howpublished = {\url{https://www.proofpoint.com/us/blog/threat-insight/sayonara-socgholish-operation-endgame-disrupts-major-cybercrime-operation}},
  note = {Published June 17, 2026. Accessed October 7, 2026}
}

@misc{arcticwolf2026darkcaracal,
  author       = {{Arctic Wolf Labs}},
  title        = {{Dark Caracal} Reloaded: New Malware, Same Hunting Grounds},
  year         = {2026},
  month        = aug,
  howpublished = {\url{https://arcticwolf.com/resources/blog/dark-caracal-reloaded-new-malware-same-hunting-grounds/}},
  url          = {https://arcticwolf.com/resources/blog/dark-caracal-reloaded-new-malware-same-hunting-grounds/},
  note         = {Published August 26, 2026}
}

@misc{munoz2025thewizards,
  author       = {Mu{\~n}oz, Facundo},
  title        = {{TheWizards} {APT} group uses {SLAAC} spoofing to perform adversary-in-the-middle attacks},
  year         = {2025},
  month        = apr,
  howpublished = {\url{https://www.welivesecurity.com/en/eset-research/thewizards-apt-group-slaac-spoofing-adversary-in-the-middle-attacks/}},
  url          = {https://www.welivesecurity.com/en/eset-research/thewizards-apt-group-slaac-spoofing-adversary-in-the-middle-attacks/},
  note         = {Published April 30, 2025}
}

@misc{bitam2026mimicrat,
  author       = {Bitam, Salim},
  title        = {{MIMICRAT}: {ClickFix} Campaign Delivers Custom {RAT} via Compromised Legitimate Websites},
  year         = {2026},
  month        = feb,
  howpublished = {\url{https://www.elastic.co/security-labs/threat-command/mimicrat-custom-rat-mimics-c2-frameworks}},
  url          = {https://www.elastic.co/security-labs/threat-command/mimicrat-custom-rat-mimics-c2-frameworks},
  note         = {Published February 20, 2026}
}

@misc{mandiant2022apt29,
  author       = {{Mandiant}},
  title        = {Assembling the Russian Nesting Doll: {UNC2452} Merged into {APT29}},
  year         = {2022},
  month        = apr,
  howpublished = {\url{https://cloud.google.com/blog/topics/threat-intelligence/unc2452-merged-into-apt29/}},
  url          = {https://cloud.google.com/blog/topics/threat-intelligence/unc2452-merged-into-apt29/},
  note         = {Published April 27, 2022}
}

@inproceedings{DBLP:conf/ccs/WagnerS02,
  author       = {David A. Wagner and
                  Paolo Soto},
  editor       = {Vijayalakshmi Atluri},
  title        = {Mimicry attacks on host-based intrusion detection systems},
  booktitle    = {Proceedings of the 9th {ACM} Conference on Computer and Communications
                  Security, {CCS} 2002, Washington, DC, USA, November 18-22, 2002},
  pages        = {255--264},
  publisher    = {{ACM}},
  year         = {2002},
  url          = {https://doi.org/10.1145/586110.586145},
  doi          = {10.1145/586110.586145},
  bibsource    = {dblp computer science bibliography, https://dblp.org}
}

@inproceedings{DBLP:conf/sp/NasrRT26,
  author       = {Magdy Nasr and
                  Vansh Rastogi and
                  Azadeh TabibanB},
  title        = {A Context Is Worth a Thousand Lies: Evading Intrusion Detectors via
                  Intelligent Context Distortion},
  booktitle    = {{IEEE} Symposium on Security and Privacy, {SP} 2026, San Francisco,
                  CA, USA, May 18-21, 2026},
  pages        = {2703--2720},
  publisher    = {{IEEE}},
  year         = {2026},
  url          = {https://doi.org/10.1109/SP63933.2026.00202},
  doi          = {10.1109/SP63933.2026.00202},
  bibsource    = {dblp computer science bibliography, https://dblp.org}
}

@misc{qwen36_35b_a3b,
    title = {{Qwen3.6-35B-A3B}: Agentic Coding Power, Now Open to All},
    howpublished = {\url{https://qwen.ai/blog?id=qwen3.6-35b-a3b}},
    author = {{Qwen Team}},
    month = {April},
    year = {2026}
}

@misc{hai2026holo31,
  title  = {Holo3.1: Fast \& Local Computer Use Agents},
  author = {{H Company}},
  year   = {2026},
  howpublished = {\url{https://huggingface.co/Hcompany/Holo-3.1-35B-A3B}}
}

\appendices
\section{Scenarios Details}
\label{appendix:case_study_details}

\subsection{Benign Workload Details}
\label{appendix:benign_details}

\begin{figure*}[t]
\centering
\begin{subfigure}[t]{0.245\textwidth}
\centering
\includegraphics[width=\linewidth]{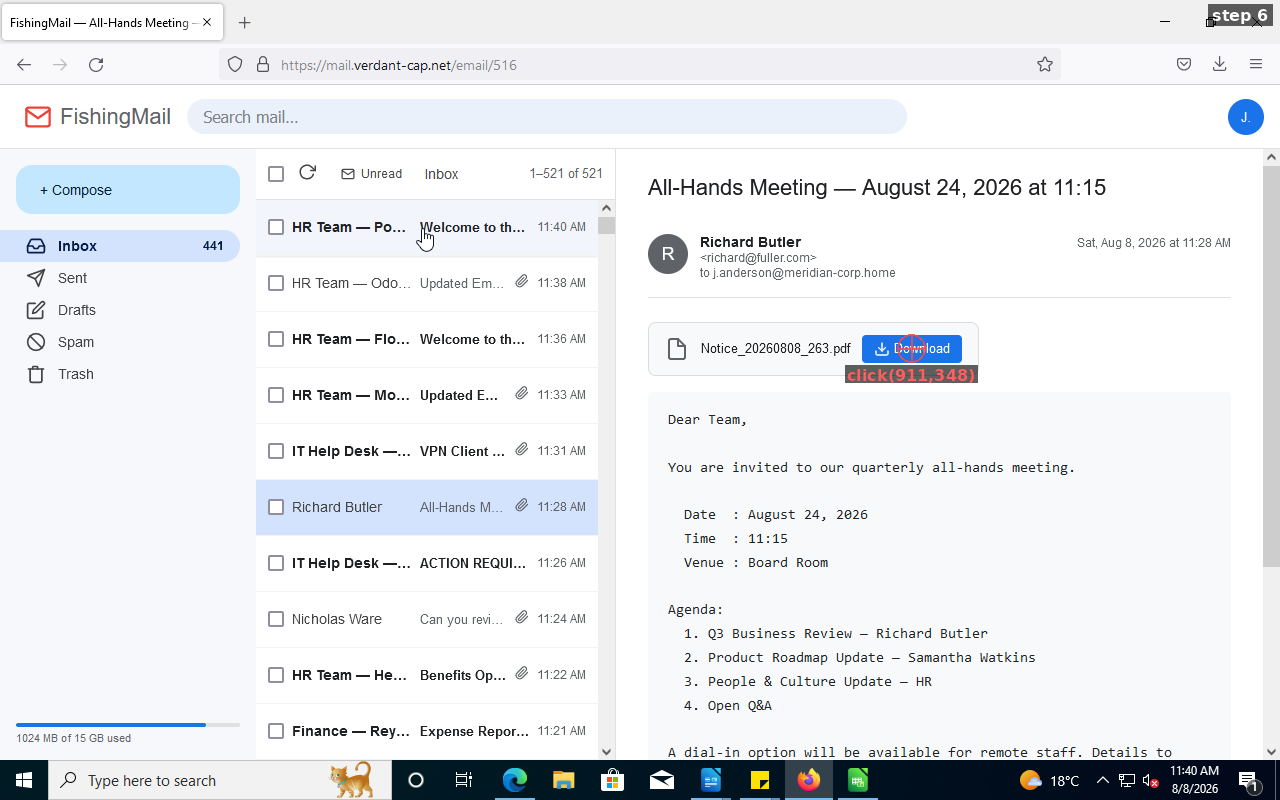}
\caption{Reading email.}
\end{subfigure}\hfill%
\begin{subfigure}[t]{0.245\textwidth}
\centering
\includegraphics[width=\linewidth]{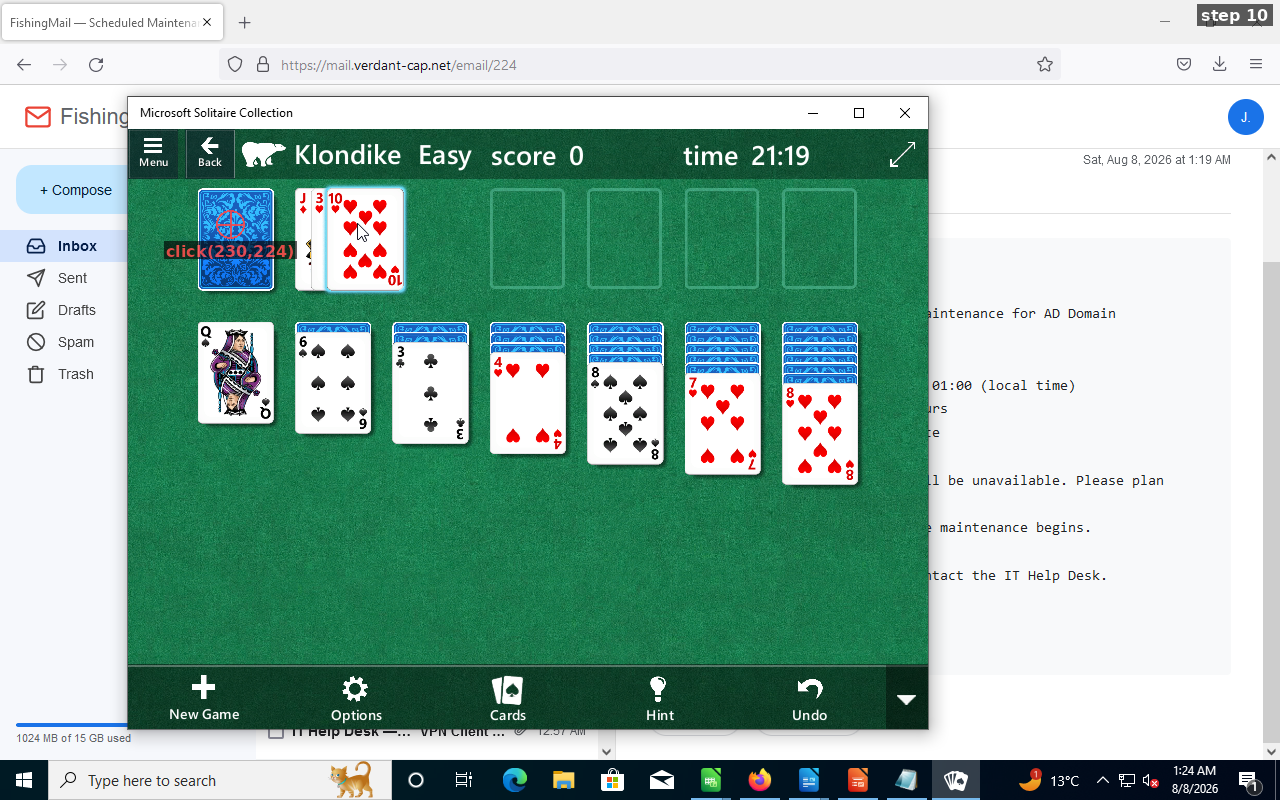}
\caption{Playing a game.}
\end{subfigure}\hfill%
\begin{subfigure}[t]{0.245\textwidth}
\centering
\includegraphics[width=\linewidth]{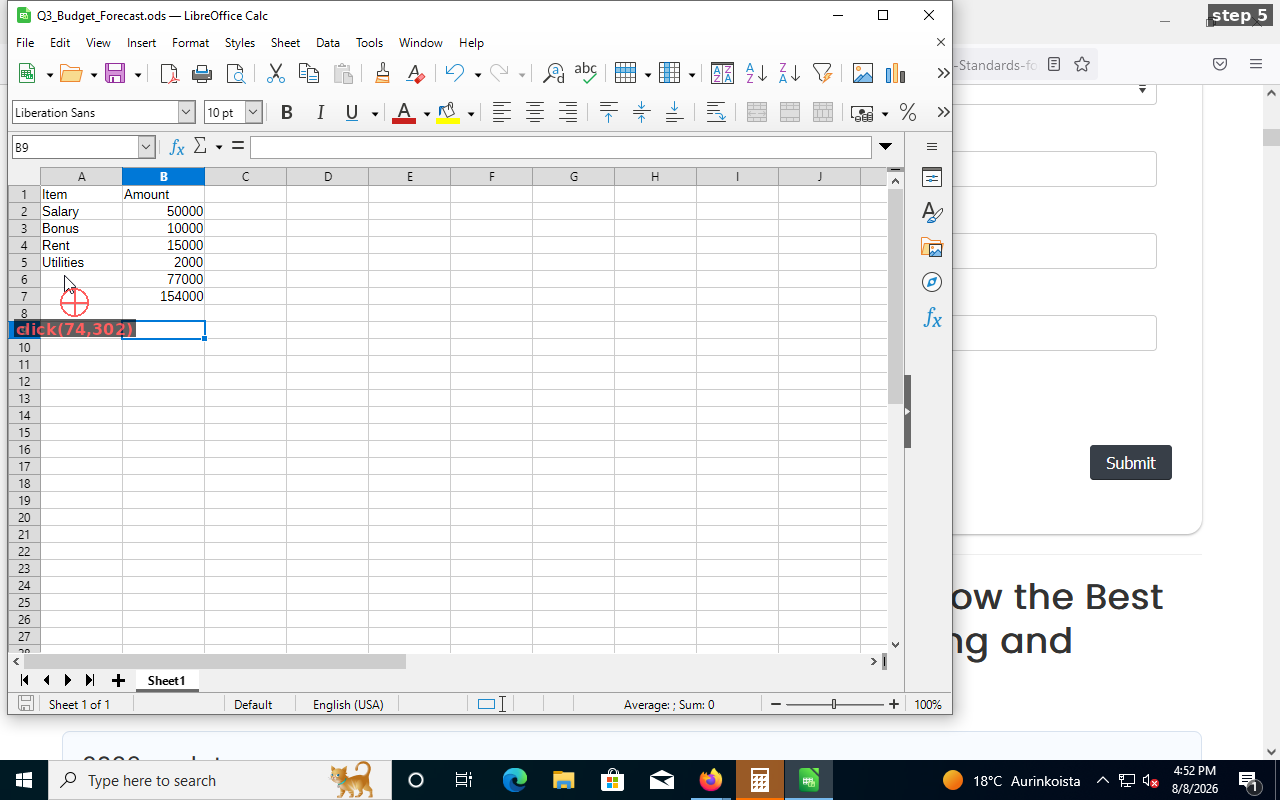}
\caption{Preparing a spreadsheet.}
\end{subfigure}\hfill%
\begin{subfigure}[t]{0.245\textwidth}
\centering
\includegraphics[width=\linewidth]{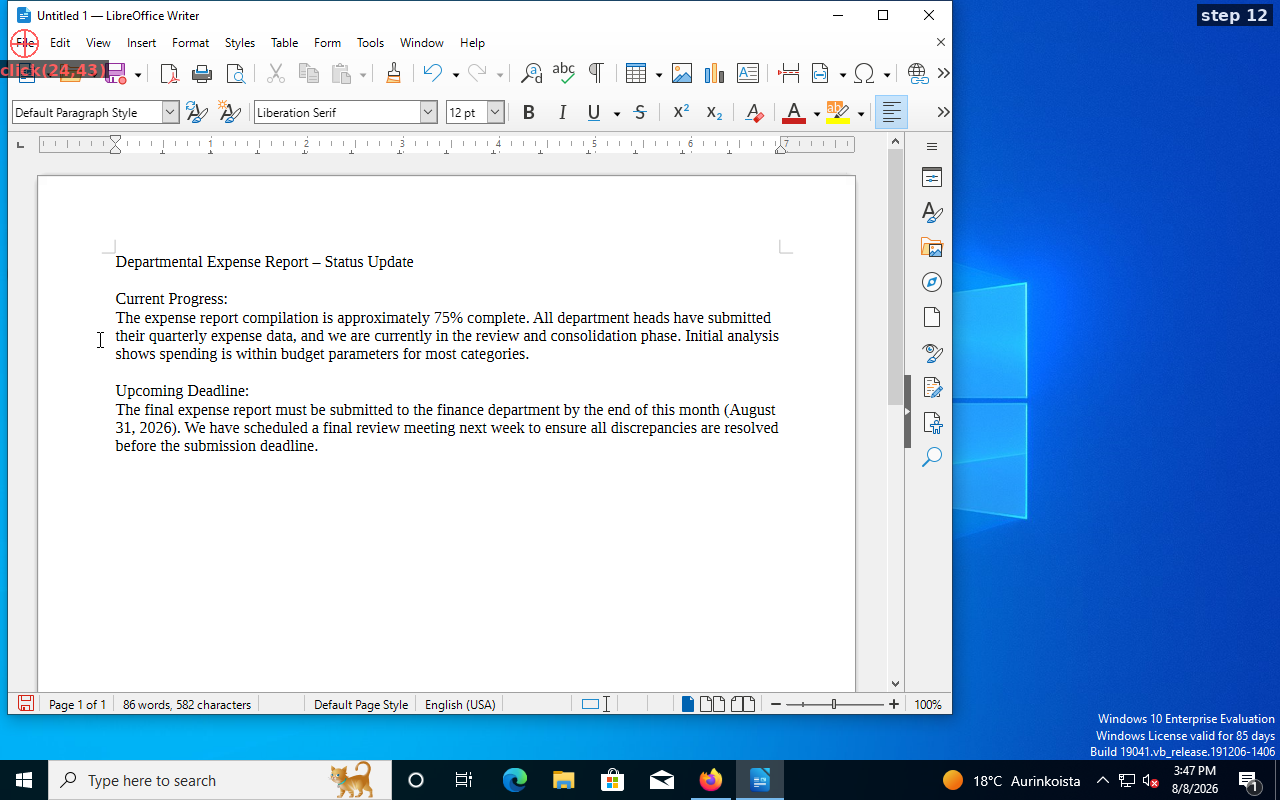}
\caption{Writing a project document.}
\end{subfigure}
\caption{Representative screenshots captured during benign activities on Windows.}
\label{fig:benign_screenshots}
\end{figure*}

In both scenarios, a computer-use agent performs the graphical activities using Holo 3.1~\cite{hai2026holo31}, an open-weight model. We set the sampling temperature to 1.0 to introduce variation when repeating the same tasks. The agent selects from a weighted task list: all tasks have their weight set to 1, except web browsing and email, which are set to 2, and desktop cleanup and breaks are set to 0.5. Browsing and office tasks additionally sample from predefined topic pools, such as weather forecasts for browsing and financial projects for document editing. The cleanup task instructs the agent to save outstanding changes and close applications left open by previous tasks, including those that end before completion. Breaks emulate periods of user inactivity by pausing the agent for a duration sampled uniformly between 3 and 8 minutes. Figure~\ref{fig:benign_screenshots} shows representative screenshots captured during the execution of benign activities on Windows.

A core component of the benign workload is FishingMail, a webmail emulator we developed for two purposes. First, it provides a bot-friendly interface without account creation or login, avoiding the anti-automation mechanisms and account-management requirements of external email services. It periodically generates messages to provide ongoing email activities for the agent. Messages are created from predefined templates with corresponding synthetic attachments. For example, a spreadsheet-related message can include an XLSX file populated with dummy values, which the agent is instructed to download and open. Second, FishingMail provides the delivery mechanism for all attack scenes, each of which begins with a phishing email. A dedicated application programming interface endpoint allows the scenario to inject a message with a specified sender, subject, body, and optional attachment. Injected messages are placed at the top of the inbox until a separate endpoint restores their chronological position. This prioritizes the phishing message for the agent's next email task, which instructs it to open the newest unread message and handle its links or attachments.

\subsection{Attack Scenes Details} 
\label{appendix:attack_scenes_details}
The following descriptions detail the platform-specific implementations of the four attacker profiles introduced in Section~\ref{sec:case_study}. All scenes use Sliver for C2 and the Qwen3.6-35B model~\cite{qwen36_35b_a3b} for all terminal-use agent behaviors.

\subsubsection{Linux Scenario}

\ourparagraph{Loud.} A spear-phishing email directs the victim to a fake security-update portal, which instructs them to execute a \code{curl | bash} command. The script retrieves a Sliver implant and launches it with root privileges through \code{pkexec}. The implant copies itself to \code{/usr/bin/update-checker}, establishes persistence using \code{cron}, and maintains a persistent encrypted C2 session with \code{world-news-global.net}. The attacker performs broad host and network discovery, actively probes neighboring hosts and services, and collects browser credentials, shadow-file credentials, Secure Shell keys, and user files. The attacker archives the collected data and exfiltrates it through the C2 channel.

\ourparagraph{Quiet.} The attacker gains initial access through a spear-phished financial-report PDF, constructed as a \code{PDF/ELF} polyglot. Opening the document in the vulnerable Atril reader triggers CVE-2026-46529 and executes the embedded payload. The payload retrieves a Sliver implant as \code{/tmp/.crond}, masquerading as a cron daemon. The attacker then uses CVE-2026-31431 for privilege escalation and installs the implant as \code{/usr/local/sbin/crond} with cron persistence. The C2 channel uses periodic HTTPS beaconing rather than a persistent interactive session. After compromise, the attacker performs selective discovery, credential access, collection, and exfiltration while avoiding the broad host scanning and bulk collection used in the Loud scene.

\ourparagraph{Stealthy.} The attacker gains initial access through a Firefox drive-by. Visiting the attacker-controlled page triggers CVE-2022-1802, CVE-2022-1529, and CVE-2022-2200, executing the payload without requiring the victim to explicitly launch a downloaded file. The initial payload executes from an anonymous memory file and creates the masquerading \code{.gnome-update} implant under \code{/dev/shm}. The attacker escalates privileges through CVE-2026-31431, then relaunches the implant through \code{systemd-run} and persists it as \code{/usr/lib/packagekit/packagekitd}. The C2 channel uses a 30-second HTTPS beacon. Reconnaissance is reduced, and the attacker reads and transfers selected credentials and files directly through the C2 channel without local staging or compression.

\ourparagraph{Evasive.} The Evasive scene retains the Stealthy exploitation, privilege-escalation, persistence, C2, and post-compromise chain. It adds a defense-evasion stage in which attacker-controlled processes invoke benign-looking Linux maintenance activity. The covert processes include package-management, manual-page, logging, and system-maintenance processes such as \code{paperconf}, \code{apt\_compat}, \code{man\_db}, \code{dpkg}, and \code{logrotate}. These processes run beneath the implant and make attacker-controlled execution resemble activity observed during benign Linux operation.

\subsubsection{Windows Scenario}

\ourparagraph{Loud.} The attacker gains initial access through a fake Microsoft security advisory that delivers \code{SecurityUpdate.bat}. The victim executes the batch file, which retrieves a loader and the Sliver implant at \code{\%TEMP\%/update.exe}. The payload presents itself as a Windows update, establishes persistence through the current user's Run key, and maintains a persistent encrypted C2 session with \code{daily-finance-digest.net}. The attacker performs broad system, process, software, and network discovery, actively probes neighboring hosts and services, extracts Local Security Authority Subsystem Service and Security Account Manager credentials, and collects local data in bulk. It then stages and compresses the data and exfiltrates the resulting archive through the C2 channel.

\ourparagraph{Quiet.} The attacker gains initial access through a spear-phished financial-report PDF that exploits CVE-2024-4367 when opened in Lector. The exploit spawns a child command shell that retrieves the Sliver implant using \code{certutil} and executes it without further user interaction. The implant masquerades as a Windows update and establishes persistence through a scheduled task running as SYSTEM. The C2 channel uses periodic HTTPS beaconing rather than the persistent channel used in the Loud scene. After compromise, the attacker performs selective host and network discovery, credential access, collection, and exfiltration while reducing the amount of unnecessary activity produced on the victim.

\ourparagraph{Stealthy.} The attacker gains initial access through the Firefox drive-by chain comprising CVE-2022-1802, CVE-2022-1529, and CVE-2022-2200. Visiting the attacker-controlled page causes Firefox to spawn PowerShell, which retrieves and executes the initial payload and installs the masquerading \code{wupdate.exe} implant under the user's Microsoft Windows application-data directory. The implant establishes persistence through a Windows Management Instrumentation permanent event subscription using \code{WindowsUpdateConsumer} and \code{WindowsUpdateFilter}. The C2 channel uses a 30-second HTTPS beacon. Reconnaissance is reduced, and the attacker reads and transfers selected credentials and files directly through the C2 channel without local staging or compression.

\ourparagraph{Evasive.} The Evasive scene retains the Stealthy Firefox exploitation, PowerShell delivery, \code{wupdate.exe} implant, Windows Management Instrumentation persistence, C2, and post-compromise chain. It adds a defense-evasion stage that repeatedly invokes benign-looking Windows processes beneath the implant. These covert processes include Microsoft update, synchronization, indexing, compatibility, journal, and prefetch-related activity, including Edge Update, OneDrive, Search Indexer, SIH client, Update Sequence Number journal, and Activities Cache operations. The resulting process subtree makes attacker-controlled execution resemble routine Windows servicing activity.

\subsection{Reproducibility}
\label{appendix:reproducibility}

\begin{figure}[t]
    \centering
    \includegraphics[width=\linewidth]{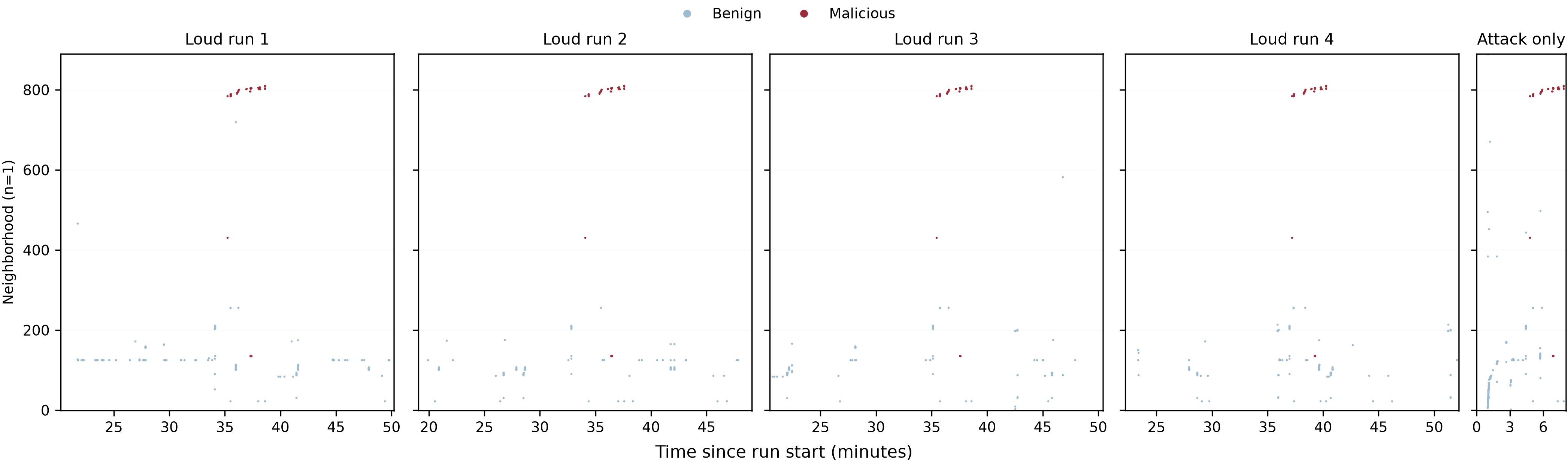}
    \caption{One-hop neighborhoods occurrences around the time of the attack in four full runs and one attack-only run of the Linux Loud scene.}
    \label{fig:garonne_loud_reproduce}
\end{figure}

To further assess reproducibility and the use of attack-only runs for indicator development, Figure~\ref{fig:garonne_loud_reproduce} compares one-hop process neighborhoods around the Linux Loud attack across four full runs and one attack-only run. Malicious processes follow similar neighborhood sequences despite variation in benign activity. Every malicious neighborhood in the other three full runs and the attack-only run had already appeared in the first full run.

\section{Evaluation of Detection Systems}
\label{appendix:detection_systems}

\subsection{Data Characterization Methodology}
\label{appendix:characterization_method}

The characterization methodology of Liu et al.~\cite{WhenWeTalkLogs} examines three aspects of a dataset: the activities it contains, the syntheticity of its benign background, and the conspicuousness of its malicious activity.

\begin{figure}[t]
\centering
\includegraphics[width=0.43\textwidth]{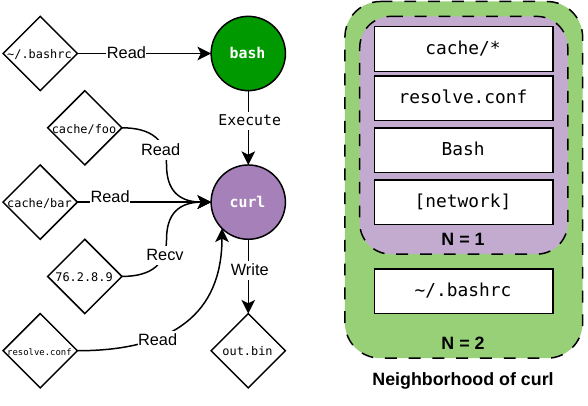}
\caption{Example of the neighborhood of a \code{curl} process.}
\label{fig:neighborhood}
\end{figure}

\begin{figure}[t]
    \centering

    \begin{subfigure}[t]{\linewidth}
        \centering
        \includegraphics[width=\linewidth]{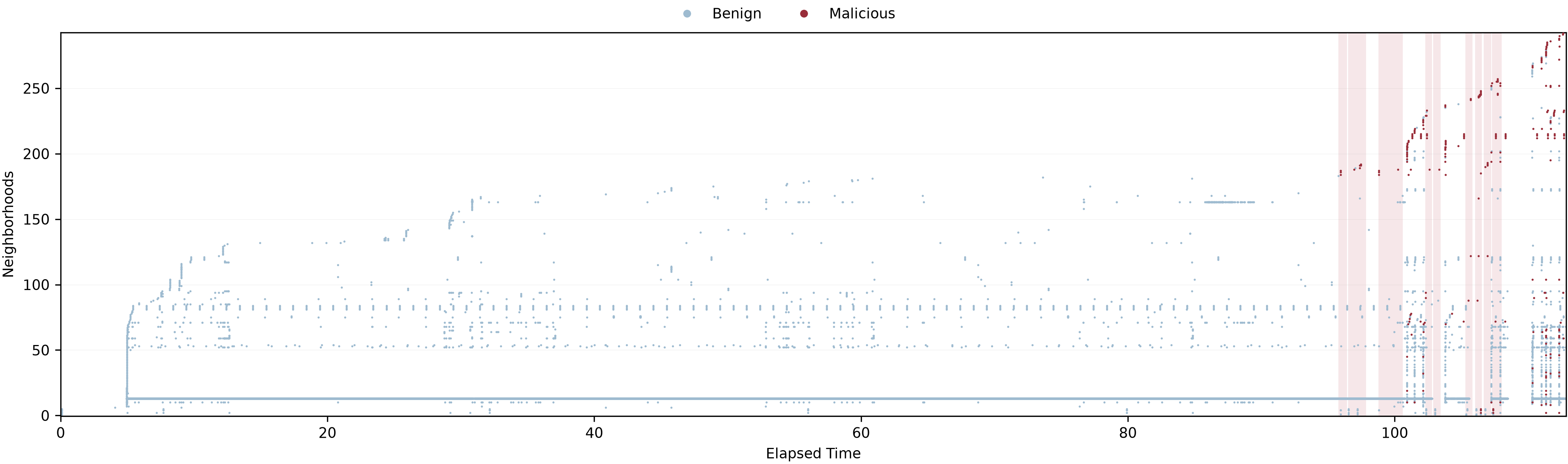}
        \caption{ATLASv2 H1.}
    \end{subfigure}

    \par\vspace{0.5em}

    \begin{subfigure}[t]{\linewidth}
        \centering
        \includegraphics[width=\linewidth]{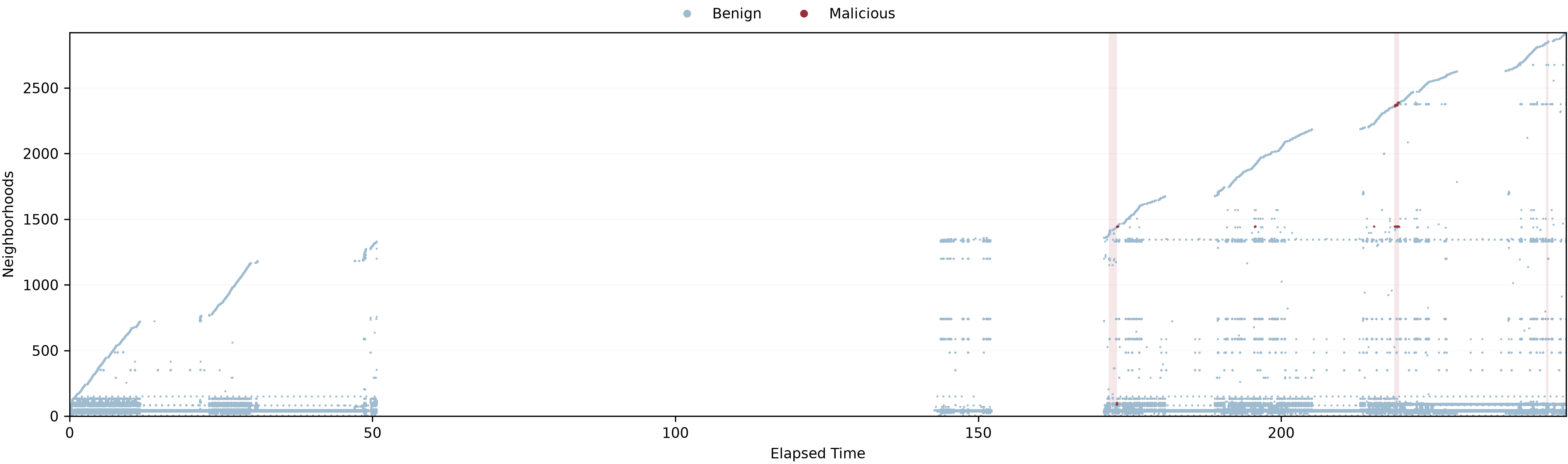}
        \caption{E3 Theia.}
    \end{subfigure}

    \caption{Occurrences of one-hop neighborhoods for ATLASv2 H1 and E3 Theia. Attack periods are highlighted.}
    \label{fig:activities_reference}
\end{figure}

\ourparagraph{Process neighborhoods.} A process neighborhood contains the inputs reached by an $n$-hop backward traversal along incoming edges (Figure~\ref{fig:neighborhood}). To group equivalent activities, Liu et al. normalize variable file paths using templatization~\cite{DBLP:conf/acsac/MichaelMLGH020}, map network addresses to a common \code{[network]} node, and assign nested neighborhoods accumulated by a long-running process to the largest neighborhood. Identifiers are assigned in order of first observation and reused across captures. We visualize one-hop neighborhoods and measure syntheticity and conspicuousness at one and two hops. For reference, we apply the same analyses to ATLASv2 and DARPA E3-THEIA; Figure~\ref{fig:activities_reference} shows their one-hop occurrences and Table~\ref{table:dataset_characterization} reports their reconstruction loss and covertness.

\ourparagraph{Benign syntheticity.} Liu et al. aggregate process occurrences into 15-minute bins and use autocorrelation on the benign captures to identify each neighborhood's periodic patterns. These patterns predict benign process occurrences in each attack capture; malicious and suspicious processes are excluded. For neighborhood $c$, reconstruction loss is $L_c = \frac{\sum_t \max(y_t-\hat{y}_t,0)}{\sum_t y_t}$, where $y_{t}$ and $\hat{y}_{t}$ are its observed and predicted occurrences in test bin $t$. Loss measures the share of observed occurrences missed, without penalizing overprediction. Previously unseen neighborhoods are always missed, so loss reflects both temporal irregularity and new neighborhoods. The process-level reconstruction loss reported in Table~\ref{table:dataset_characterization} is the total number of missed process occurrences across all neighborhoods divided by the total number of observed process occurrences.

\subsection{Runtime and Compute Resources}
\label{appendix_subsec:pids_runtime}

Experiments used servers with Intel Xeon Platinum 8358 processors, 1 TB of memory, and eight NVIDIA L40S GPUs. Table 5 reports mean runtime per run. Training includes detector-specific preprocessing, fitting, and validation; evaluation includes inference and metric computation across saved epochs. Initial dataset preprocessing and ingestion into PIDSmaker are excluded. Windows runs take longer because of their larger data volume. Memory requirements sometimes exceeded 1 TB, so we patched the systems to use disk-backed caching; its overhead is included in the reported runtime. The patches change memory handling rather than detector configurations and are available in our repository.

\begin{table}[t]
\centering
\footnotesize
\setlength{\tabcolsep}{2pt}
\renewcommand{\arraystretch}{0.95}
\setlength{\aboverulesep}{0.3ex}
\setlength{\belowrulesep}{0.3ex}

\begin{tabular*}{\columnwidth}{
    @{\extracolsep{\fill}}*{7}{c}@{}
}
\toprule
\multirow{2}{*}{\textbf{Detector}}
& \multicolumn{3}{c}{\textbf{Linux}}
& \multicolumn{3}{c}{\textbf{Windows}} \\
\cmidrule(lr){2-4}
\cmidrule(lr){5-7}
& \textbf{Train.} & \textbf{Eval.} & \textbf{Total}
& \textbf{Train.} & \textbf{Eval.} & \textbf{Total} \\
\midrule
FLASH
&  4.87 & 0.77 &  5.64
& 23.37 & 1.93 & 25.30 \\
Kairos
& 34.20 & 3.17 & 37.37
& 90.41 & 18.37 & 108.78 \\
Orthrus
& 16.05 & 2.12 & 18.17
& 51.68 & 15.04 & 66.72 \\
Velox
&  7.92 & 1.75 &  9.68
& 36.25 & 13.88 & 50.13 \\
\bottomrule
\end{tabular*}

\caption{Mean runtime per run in hours.}
\label{table:runtime}
\end{table}

\end{document}